\documentclass[%
 reprint,
 amsmath,amssymb,
 aps,
]{revtex4}

\usepackage{graphicx}
\usepackage{dcolumn}
\usepackage{bm}
\usepackage{subfigure}
\usepackage{hyperref}
\usepackage{xcolor}

\newcommand{\ii}{\mathrm{i}}
\newcommand{\Tr}{\operatorname{Tr}}
\numberwithin{equation}{section}

\begin{document}

\preprint{APS/123-QED}

\title{Entanglement harvesting in four-dimensional traversable wormholes}

\author{Shun Jiang}
\email{shunjiang@mail.bnu.edu.cn}
\author{Xiangdong Zhang}
\email{Corresponding author. scxdzhang@scut.edu.cn}
\affiliation{School of Physics and Optoelectronics, South China University of Technology, Guangzhou 510641, China\\}
\date{\today}

\begin{abstract}
We present the first numerical study of vacuum entanglement harvesting in a four-dimensional traversable wormhole spacetime, extending this operational probe of the quantum vacuum to a geometry in which two asymptotic regions are connected through a throat without an event horizon. Two identical static Unruh--DeWitt detectors interact locally with a massless, minimally coupled quantum scalar field in the static vacuum of a zero-tidal-force wormhole. For two radial configurations and several choices of the detector energy gap and Gaussian switching width, we examine how the wormhole geometry affects the entanglement acquired by the detectors. In one configuration the detectors are placed symmetrically on opposite sides of the throat; in the other, one detector is fixed at the throat and the other lies in an exterior region. For all detector parameters considered, we find that the wormhole geometry suppresses both the amount of entanglement acquired by the detectors and the maximum proper separation at which they can become entangled, compared with the Minkowski vacuum at equal proper separation. Moreover, for identical detector parameters, the entanglement range is larger when one detector sits at the throat than when the detectors are placed symmetrically across it. These results suggest that the global spatial connectivity of the wormhole leaves an imprint on vacuum entanglement harvesting and highlight the role of the throat in determining the range over which entanglement can be harvested.

\end{abstract}


\maketitle

\section{INTRODUCTION}

The quantum vacuum contains entanglement between spatially separated regions, reflecting a deep connection between local observables and the global structure of a quantum field state. The Reeh-Schlieder theorem establishes the cyclicity of the vacuum for local field algebras and provides a natural starting point for understanding vacuum entanglement \cite{Reeh:1961ujh}. Summers and Werner went further, demonstrating the nonlocal character of vacuum entanglement through violations of Bell's inequalities \cite{Summers:1985pzz}. These results raise a natural question: how can vacuum entanglement be extracted and quantified using localized quantum systems?

Unruh-DeWitt (UDW) detectors offer a simple physical model with which to address this question. Each detector is described as a two-level system that couples locally to the quantum field through a monopole interaction \cite{Unruh:1976db,DeWitt:1980hx}. One early study of vacuum correlations with localized matter systems is Valentini's analysis of correlations between spacelike-separated atoms in quantum electrodynamics \cite{Valentini:1991eah}. Reznik later showed that two initially unentangled probes can become entangled simply by interacting locally with the field vacuum \cite{Reznik:2002fz}; Reznik, Retzker, and Silman subsequently extended this approach to probe Bell correlations in the vacuum \cite{Reznik:2003mnx}. In a typical entanglement harvesting protocol, two detectors, initially prepared in their ground states, interact locally with a quantum field. After the interaction, their joint reduced state is obtained by tracing out the field degrees of freedom and is then analyzed for entanglement. If the two interaction regions are strictly spacelike separated, any entanglement acquired by the detectors serves as a witness to preexisting entanglement in the field. Entanglement harvesting thus provides an operational link between the entanglement structure of quantum fields and entanglement measures defined for finite-dimensional quantum systems.

Entanglement harvesting has since been studied extensively across a wide range of detector protocols and physical settings. The amount and range of harvested entanglement depend on the detectors' switching functions, spatial extent, energy gaps, and motion \cite{Pozas-Kerstjens:2015gta,Salton:2014jaa}. These factors govern the balance between nonlocal field correlations and local excitation noise.

In curved spacetime, entanglement harvesting has emerged as an operational probe of geometry and global spacetime structure. Ver Steeg and Menicucci showed that two detectors can use their harvested entanglement to distinguish the de Sitter vacuum from a Minkowski thermal state, even when the single-detector thermal responses are indistinguishable \cite{VerSteeg:2007xs}. Mart\'in-Mart\'inez, Smith, and Terno showed that detector responses and correlations can distinguish locally flat but topologically nontrivial spacetimes \cite{Martin-Martinez:2015qwa}. A series of investigations in BTZ black hole backgrounds, two-dimensional Schwarzschild spacetime, and dynamical gravitational collapse scenarios have clarified the distinct roles that horizon proximity, gravitational redshift, and the choice of field state play in the harvesting of quantum correlations \cite{Henderson:2017yuv,Tjoa:2020eqh}. For four-dimensional Schwarzschild black holes, gravitational lensing of the vacuum entanglement was shown to enhance entanglement harvesting near caustics \cite{Caribe:2023fhr}. Both gravitational waves and cosmic strings have been shown to leave recognizable signatures in the correlations between detectors, further highlighting the sensitivity of entanglement harvesting to spacetime geometry and global structure \cite{Xu:2020pbj,Ji:2024fcq}.

Wormhole backgrounds have also been explored in entanglement harvesting, but so far only within lower-dimensional toy models. Sab\'in studied qubit entanglement in an effectively one-dimensional analogue of an Ellis wormhole \cite{Sabin:2020ans}, while Liu et al. investigated correlation harvesting in a nontraversable $(2+1)$-dimensional BTZ wormhole \cite{Liu:2025zts}. Extending these investigations to four-dimensional wormholes remains, to our knowledge, an unexplored direction. This gap is particularly significant because traversable wormholes have a causal structure fundamentally different from that of their nontraversable counterparts: they permit communication between the two asymptotic regions through a throat without an event horizon, and they are genuine four-dimensional geometries. Understanding how the geometry of a four-dimensional traversable wormhole influences entanglement harvesting is therefore of particular interest.

In this work, we study entanglement harvesting by two UDW detectors in a four-dimensional zero-tidal-force wormhole, one of the simplest traversable wormhole models \cite{Morris:1988cz}. We consider two configurations: either the two detectors are positioned symmetrically on opposite sides of the throat, or one detector is fixed at the throat while the position of the other is varied. By comparing the harvested entanglement with that obtained in Minkowski spacetime at the same proper detector separation, we examine how the throat and the spatial connectivity of the four-dimensional wormhole influence entanglement harvesting. To our knowledge, this constitutes the first study of entanglement harvesting in a four-dimensional wormhole spacetime.

\section{SETUP}

In this section, we introduce the zero-tidal wormhole geometry, review the quantization of a minimally coupled massless scalar field on this background, and present the corresponding vacuum two-point function. We then describe the entanglement harvesting protocol for two Unruh-DeWitt (UDW) detectors.

\subsection{Wormhole geometry and the quantum field vacuum}

We consider a static, spherically symmetric, zero-tidal traversable wormhole with the metric \cite{Morris:1988cz,Jiang:2026xxk}
\begin{equation}
  ds^2=-dt^2+\frac{dr^2}{1-b_0/r}
 +r^2(d\theta^2+\sin^2\theta d\varphi^2), \qquad r\geq b_0,
\end{equation}
where $b_0>0$ is the radius of the throat. The redshift function vanishes, and the shape function is constant, $b(r)=b_0$. The two asymptotically flat regions are connected through the throat at $r=b_0$. To describe both sides of the throat in a single coordinate system, we introduce the signed proper radial coordinate
\begin{equation}
 r_*=\pm\int_{b_0}^{r}\frac{dr_1}{\sqrt{1-b_0/r_1}}.
\end{equation}
The regions $r_*>0$ and $r_*<0$ correspond to the right and left sides, respectively, with the throat located at $r_*=0$. 

We consider a real minimally coupled massless scalar field $\phi$ satisfying
\begin{equation}
\Box\phi=0.
\end{equation}
Using time translation and spherical symmetries, we write the positive-frequency modes as \cite{Jiang:2026xxk} 
\begin{equation}
 u^{P}_{\omega l m}(x)
 =\frac{e^{-i\omega t}}{\sqrt{4\pi\omega}}
 \frac{R^{P}_{\omega l}(r_*)}{r(r_*)}
 Y_{l m}(\theta,\varphi),
 \qquad \omega>0,\qquad P\in\{L,R\},\label{modes}
\end{equation}
where $Y_{l m}$ are spherical harmonics. The radial functions satisfy
\begin{equation}
 \frac{d^2 R^{P}_{\omega l}}{dr_*^2}
 +[\omega^2-V_l(r)]R^{P}_{\omega l}=0,
 \qquad
 V_l(r)=\frac{l(l+1)}{r^2}+\frac{b_0}{2r^3}.\label{radial}
\end{equation}

Following \cite{Jiang:2026xxk}, the radial modes are specified by the respective boundary conditions
\begin{align}
 R^{L}_{\omega l}(r_*)&\sim
 \begin{cases}
 e^{i\omega r_*}+\mathcal R^{L}_{\omega l}e^{-i\omega r_*},
 &r_*\rightarrow-\infty,\\
 \mathcal T^{L}_{\omega l}e^{i\omega r_*},
 &r_*\rightarrow+\infty,
 \end{cases}\\
 R^{R}_{\omega l}(r_*)&\sim
 \begin{cases}
 \mathcal T^{R}_{\omega l}e^{-i\omega r_*},
 &r_*\rightarrow-\infty,\\
 e^{-i\omega r_*}+\mathcal R^{R}_{\omega l}e^{i\omega r_*},
 &r_*\rightarrow+\infty.
 \end{cases}
\end{align}
Here, $\mathcal R^{P}_{\omega l}$ and $\mathcal T^{P}_{\omega l}$ are the reflection and transmission amplitudes.

The quantum field operator is expanded as
\begin{equation}
 \hat\phi(x)=\sum_{P=L,R}\sum_{l=0}^{\infty}\sum_{m=-l}^{l}
 \int_0^\infty d\omega
 \left[
 \hat a^{P}_{\omega lm}u^{P}_{\omega lm}(x)
 +\hat a^{P\dagger}_{\omega lm}u^{P*}_{\omega lm}(x)
 \right],
\end{equation}
where the creation and annihilation operators satisfy
\begin{equation}
 [\hat a^{P}_{\omega l m},\hat a^{P'\dagger}_{\omega' l'm'}]
 =\delta_{PP'}\delta_{l l'}\delta_{mm'}\delta(\omega-\omega'),
 \qquad [\hat a^{P}_{\omega lm},\hat a^{P'}_{\omega'l'm'}]=0.
\end{equation}
We choose the vacuum state $|0\rangle$ defined with respect to the global static time $t$, satisfying
\begin{equation}
 \hat a^{L}_{\omega lm}|0\rangle
 =\hat a^{R}_{\omega lm}|0\rangle=0.
\end{equation}
The corresponding Wightman two-point function is
\begin{equation}
 W(x,x')\equiv\langle0|\hat\phi(x)\hat\phi(x')|0\rangle
 =\sum_{P=L,R}\sum_{l,m}\int_0^\infty d\omega\,
 u^{P}_{\omega lm}(x)u^{P*}_{\omega l m}(x').
\end{equation}
Using (\ref{modes}), this can be written as
\begin{equation}
 \begin{aligned}
 W(x,x')={}
 \frac{1}{16\pi^2}\sum_{l=0}^{\infty}(2l+1)P_l(\cos\gamma)
 \int_0^\infty\frac{d\omega}{\omega}
 e^{-i\omega(t-t')}G_{l\omega}(x,x')
 \end{aligned}\label{twopintfunction}
\end{equation}
where 
\begin{eqnarray}
	G_{l\omega}(x,x')=\frac{R^{L}_{\omega l}(r_*)}{r}\frac{R^{L*}_{\omega l}(r_*')}{r'}+\frac{R^{R}_{\omega l}(r_*)}{r}\frac{R^{R*}_{\omega l}(r_*')}{r'}.
\end{eqnarray}
Here $P_l$ denotes the Legendre polynomial and the angular separation between the two points is specified by
\begin{equation}
 \cos\gamma=\cos\theta\cos\theta'
 +\sin\theta\sin\theta'\cos(\varphi-\varphi').
\end{equation}

\subsection{Entanglement harvesting with two UDW detectors}

We consider two static observers following the worldlines $x_A(t)$ and $x_B(t)$, each carrying a UDW detector initially prepared in its ground state. Using synchronized switching functions, the detectors couple locally to a quantum scalar field initially in its vacuum state. After the coupling is switched off, we trace out the field degrees of freedom and quantify the entanglement between the two detectors using their joint reduced state. When the interaction regions are spacelike separated, the detectors cannot exchange signals through the field, and any entanglement they acquire originates from preexisting vacuum entanglement \cite{Reznik:2002fz}. We analyze this process using the standard weak-coupling perturbative approach \cite{Pozas-Kerstjens:2015gta}.

We model each detector as a pointlike two-level system characterized by a ground state $|g_D\rangle$, an excited state $|e_D\rangle$, and an energy gap $\Omega_D > 0$. The detectors follow static worldlines given by $x_D(t)=(t,r_{*D},\theta_D,\varphi_D)$, where the index $D \in \{A,B\}$ labels the respective observer. In the interaction picture, the monopole operator takes the form \cite{Pozas-Kerstjens:2015gta}
\begin{equation}
 \hat\mu_D(t)=\hat\sigma_D^+e^{i\Omega_D t}+\hat\sigma_D^-e^{-i\Omega_D t},
 \qquad
 \hat\sigma_D^+=|e_D\rangle\langle g_D|,\quad \hat\sigma_D^-=|g_D\rangle\langle e_D|.
\end{equation}
Here we have used $\tau_D=t$ along the static worldlines. The interaction Hamiltonian for the two detectors and the quantum scalar field is given by
\begin{equation}
 \hat H_I(t)=\sum_{D=A,B}\lambda_D\chi_D(t)
 \hat\mu_D(t)\hat\phi\bigl(x_D(t)\bigr),
\end{equation}
where $\lambda_D$ is the coupling constant and the real function $\chi_D(t)$ is the switching function. We use Gaussian switching functions with a common central time,
\begin{equation}
 \chi_D(t)=e^{-(t-t_0)^2/T_D^2},
\end{equation}
where $T_D$ is the switching width and $t_0$ is the center of the switching function. In the following comparison of different spatial configurations, we set $T_A=T_B=T$, $\Omega_A=\Omega_B=\Omega$, and $\lambda_A=\lambda_B=\lambda$. We choose the common switching center as the origin of time, $t_0=0$.

Before the interaction, the initial state of the system is given by
\begin{equation}
 \hat\rho_0=|g_Ag_B\rangle\langle g_Ag_B|\otimes|0\rangle\langle0|.
\end{equation}
In the interaction picture, the time-evolution operator is given by
\begin{equation}
\hat U=\mathcal T\exp\left[-i\int_{-\infty}^{\infty}dt\hat H_I(t)\right],
\end{equation}
where $\mathcal T$ denotes time ordering. For weak coupling, we expand $\hat U$ to second order in $\lambda$ using the Dyson series:
\begin{equation}
\hat U=\mathbb I-i\int_{-\infty}^{\infty}dt\hat H_I(t)
-\int_{-\infty}^{\infty}dt\int_{-\infty}^{t}dt'\hat H_I(t)\hat H_I(t')+O(\lambda^3).
\end{equation}
After the interaction, tracing over the field degrees of freedom yields the reduced detector density matrix
\begin{equation}
 \hat\rho_{AB}=\Tr_\phi(\hat U\hat\rho_0\hat U^\dagger).
\end{equation}
In the ordered basis $\{|g_Ag_B\rangle,|e_Ag_B\rangle,|g_Ae_B\rangle,|e_Ae_B\rangle\}$, retaining terms up to second order in the couplings gives
\begin{equation}
 \rho_{AB}=\begin{pmatrix}
 1- L_{AA}- L_{BB}&0&0&M^*\\
 0& L_{AA}& L_{AB}&0\\
 0& L_{BA}& L_{BB}&0\\
 M&0&0&0
 \end{pmatrix}+O(\lambda^4).\label{rhoAB}
\end{equation}
The excitation probability of detector $A$ and the coherence between the single-excitation states are given by
\begin{equation}
 L_{AA}=\lambda_A^2\int_{-\infty}^{\infty}dt\int_{-\infty}^{\infty}dt'\chi_A(t)\chi_A(t')e^{-i\Omega_A(t-t')}W(x_A(t),x_A(t')),\label{LAA}
\end{equation}
and
\begin{equation}
 \begin{aligned}
 L_{AB}={}&\lambda_A\lambda_B
 \int_{-\infty}^{\infty}dt\int_{-\infty}^{\infty}dt'
 \chi_A(t)\chi_B(t')e^{i\Omega_A t-i\Omega_B t'}\\
 &\times W(x_B(t'),x_A(t)),
 \end{aligned}
\end{equation}
respectively. The excitation probability $ L_{BB}$ follows from (\ref{LAA}) by replacing $A$ with $B$, and $L_{BA}=L_{AB}^*$. The coherence between the joint ground state and the doubly excited state is
\begin{equation}
 \begin{aligned}
  M={}&-\lambda_A\lambda_B
 \int_{-\infty}^{\infty}dt\int_{-\infty}^{t}dt'
 \Bigl[
 \chi_A(t)\chi_B(t')e^{i\Omega_A t+i\Omega_B t'}
 W\left(x_A(t),x_B(t')\right)\\
 &+\chi_B(t)\chi_A(t')e^{i\Omega_B t+i\Omega_A t'}
 W\left(x_B(t),x_A(t')\right)
 \Bigr].
 \end{aligned}\label{M1o}
\end{equation}
Substituting (\ref{twopintfunction}) into these expressions gives the detector responses and correlations in the wormhole vacuum. Following \cite{Caribe:2023fhr}, we perform both time integrations in (\ref{LAA}), which yields
\begin{eqnarray}
	L_{AA}=\sum_{l=0}^{\infty}\int_{0}^{\infty}d\omega\frac{\lambda_A^2T_A^2}{16\pi}(2l+1)\frac{G_{l\omega}(x_A,x_A)}{\omega}e^{-\frac{1}{2}(\Omega+\omega)^2T_A^2}:=\sum_{l=0}^{\infty}\int_{0}^{\infty}d\omega I_{\text{LAA},l}, \label{LAA1}
\end{eqnarray}
Similarly, the expression for $\mathcal{L}_{BB}$ can be obtained by simply replacing the label $A$ with $B$ in the above expression. Analogously, for $M$, we have
\begin{eqnarray}
M=-\sum_{l=0}^{\infty}\int_{0}^{\infty}\frac{d\omega}{\omega}\frac{\lambda_A\lambda_BT_AT_B}{32\pi}(2l+1)P_{l}(\cos\gamma)\times\nonumber\\
\left( e^{-\frac{\mu_A^2 T_A^2 + \nu_B^2 T_B^2}{4}} \left(1 - i \mathrm{erfi}\left[\frac{\nu_B T_B - \mu_A T_A}{2\sqrt{2}} \right] \right) G_{l\omega}(x_A, x_B) \right.\nonumber \\
\left. + e^{-\frac{\mu_B^2 T_B^2 + \nu_A^2 T_A^2}{4}} \left(1 - i \mathrm{erfi}\left[\frac{\nu_A T_A - \mu_B T_B}{2\sqrt{2}} \right] \right) G_{l\omega}(x_B, x_A) \right):=\sum_{l=0}^{\infty}\int_{0}^{\infty}d\omega I_{\text{M},l},\label{M1}
\end{eqnarray}
where $\mu_D=\Omega_D-\omega$ and $\nu_D=\Omega_D+\omega$.

We quantify the entanglement between the detectors using the negativity, whose positivity signals entanglement \cite{Vidal:2002zz}. For the reduced state in (\ref{rhoAB}), the negativity takes the form \cite{Pozas-Kerstjens:2015gta}
\begin{equation}
\mathcal N=
\max\left\{0,
\sqrt{\left(\frac{L_{AA}-L_{BB}}{2}\right)^2
	+|M|^2}
-\frac{L_{AA}+L_{BB}}{2}
\right\}+O(\lambda^4).
\end{equation}
At leading order, the two detectors become entangled when
\begin{equation}
|M|>\sqrt{L_{AA}L_{BB}},
\end{equation}
reflecting the competition between nonlocal correlations and local excitation noise.

To investigate how the wormhole geometry influences entanglement harvesting, we consider two representative spatial configurations of the detectors. The first is a symmetric configuration, in which the two detectors are placed at equal proper distances on opposite sides of the throat. Since the wormhole geometry is symmetric under reflection across the throat, this configuration provides a natural setting for examining how the geometric symmetry is reflected in the entanglement harvested by the two detectors.

The second configuration places one detector at the throat and the other in an exterior region. Since the throat connects the two sides of the wormhole, this configuration allows us to investigate entanglement harvesting between the throat and regions away from it, and to examine how the harvested entanglement varies as the second detector moves farther away from the throat.

Together, these two configurations provide complementary perspectives on the role of the wormhole geometry in entanglement harvesting: the first probes the consequences of its reflection symmetry, while the second explores entanglement harvesting between the throat and the surrounding exterior regions.

In both configurations, the two detectors have identical energy gaps and are placed at the same angular coordinates, corresponding to $\gamma=0$. The configurations are specified by the proper radial separation $d>0$ as follows:
\begin{align}
 \text{Symmetric:}\qquad
 &(r_{*A},r_{*B})=(-d/2,d/2),
 &r_A=r_B=r(d/2),\\
 \text{Throat:}\qquad
 &(r_{*A},r_{*B})=(0,d),
 &r_A=b_0,\quad r_B=r(d).
\end{align}
In the first configuration, the detectors lie on opposite sides of the throat, and their positions vary symmetrically with $d$. In the second, detector $A$ is fixed at the throat while the position of detector $B$ is varied. Both detectors remain static during each interaction. 

To examine the effect of the wormhole geometry, we compare our results with those for static detectors in the four-dimensional Minkowski vacuum, keeping the detector parameters, switching functions, and proper separation $d$ unchanged. The Wightman function of a massless scalar field in Minkowski spacetime is \cite{Hollands:2019whz}
\begin{equation}
 W_{\mathrm M}(t,\bm x;t',\bm x')
 =-\frac{1}{4\pi^2}
 \lim_{\epsilon\to0^+}
 \frac{1}{(t-t'-\ii\epsilon)^2-|\bm x-\bm x'|^2}.
\end{equation}
For identical pointlike detectors with synchronized Gaussian switching functions, these quantities can be evaluated analytically \cite{Pozas-Kerstjens:2015gta}. The resulting negativity provides the flat-spacetime reference for comparison with the wormhole spacetime.
\section{Numerical Results}

In this section, we investigate how the wormhole geometry influences entanglement harvesting by presenting numerical results for the two detector configurations introduced in the previous section. We work to leading nonvanishing order in the common coupling $\lambda$. All response functions, nonlocal amplitudes, and negativities shown below are quoted with the common factor
$\lambda^2$ divided out. Equivalently, we set $\lambda=1$ in the second-order expressions for plotting purposes. To isolate the effects associated with the background geometry, we compare the results obtained in the wormhole spacetime with those in Minkowski spacetime, using identical detector parameters and matching proper spatial separations. We first describe the criteria used to select the detector parameters and the corresponding reference configurations. We then present and compare the entanglement harvesting results for the symmetric and throat configurations, respectively, focusing on how the spatial arrangement of the detectors and their separation from the throat affect the harvested entanglement.

\subsection{Parameter Selection and Minkowski Comparison}

To compare entanglement harvesting in the wormhole spacetime with that in Minkowski spacetime, we first select a set of reference configurations for the two detector arrangements. For the symmetric configuration, we choose
\begin{equation}
(r_A,r_B)=(\frac{3}{2}b_0,\frac{3}{2}b_0),\quad
(\frac{11}{5}b_0,\frac{11}{5}b_0),\quad
(3b_0,3b_0).
\end{equation}
For the throat configuration, we choose
\begin{equation}
(r_A,r_B)=(b_0,\frac{9}{5}b_0),\quad
(b_0,\frac{13}{5}b_0),\quad
(b_0,\frac{22}{5}b_0),
\end{equation}
where detector $A$ is fixed at the throat and detector $B$ is located in the exterior region.

For each selected reference pair $(r_A,r_B)$, we require that more than $99.99\%$ of the Gaussian integration weight be supported in the spacelike-separated region. The corresponding proper spatial
separation $D$ is determined by $D=|r_*(r_A)-r_*(r_B)|$. Since the detectors are static and their proper times coincide with the coordinate time, two interaction events are spacelike separated when $|t_A-t_B|<D$. Accordingly, we define
\begin{equation}
\mathcal R_{\mathrm{sp}}(T,D)=
\frac{
	\int dt_A\,dt_B\chi_A(t_A)\chi_B(t_B)\Theta\left(d^2-(t_A-t_B)^2\right)}
{\int dt_Adt_B\chi_A(t_A)\chi_B(t_B)},
\end{equation}
where $T$ is the switching width. Since the spacelike separation condition takes the same form in both spacetimes, $\mathcal R_{\mathrm{sp}}$ is identical for the wormhole and Minkowski spacetimes
at fixed $T$ and $D$. Thus, for each reference pair $(r_A,r_B)$, we impose
\begin{equation}
\mathcal R_{\mathrm{sp}}(T,D)>0.9999.
\end{equation}
We emphasize that the above criterion is introduced to guide the choice of the Gaussian switching width $T$, such that the interaction events of the two detectors are predominantly spacelike separated. Since Gaussian switching functions have noncompact support, this criterion alone cannot completely exclude the influence of field-mediated communication. A more direct assessment of its contribution to the entanglement acquired by the detectors will be provided below by examining the symmetric and antisymmetric parts of the Wightman function.

With the switching width selected according to this condition, we further choose the detector energy gap $\Omega$ such that the negativity in Minkowski spacetime is strictly positive for the same detector parameters and proper spatial separation. This ensures that the flat-spacetime comparison provides a nontrivial reference for assessing the effects of the wormhole geometry.

For the symmetric configurations $(r_A=r_B=r)$, the resulting parameter sets are
\begin{eqnarray}
\begin{aligned}
	(r/b_0,T/b_0,\Omega b_0)={}&(\frac{3}{2},\frac{39}{50},5),\\
	&(\frac{11}{5},\frac{33}{25},3),\\
	&(3,\frac{231}{125},2).
	\end{aligned}\label{symmetric parameter}
\end{eqnarray}
For the throat configurations $(r_A=b_0,r_B=r)$, the resulting parameter sets are
\begin{eqnarray}
\begin{aligned}
(r/b_0,T/b_0,\Omega b_0)={}&(\frac{9}{5},\frac{103}{200},8),\\
&(\frac{13}{5},\frac{39}{50},5),\\
&(\frac{22}{5},\frac{33}{25},3).
\end{aligned}\label{throat parameter}
\end{eqnarray}

These choices ensure that both selection criteria are satisfied at the corresponding reference positions. For each set of detector parameters, we subsequently keep the switching width $T$ and the energy gap $\Omega$ fixed and vary the proper separation $D$ between the detectors to investigate the spatial dependence of entanglement harvesting.

\subsection{Entanglement Harvesting in the Symmetric Configuration}

We now investigate entanglement harvesting in the three selected symmetric configurations. We focus on the local excitation probabilities $L_{AA}$ and $L_{BB}$, the nonlocal correlation term $M$, and the resulting negativity $\mathcal{N}$. We compare the results with those obtained in the Minkowski vacuum in flat spacetime. For a consistent comparison, the same detector parameters and proper spatial separations are used in both cases. This comparison allows us to identify how the wormhole geometry modifies the entanglement harvested.

To evaluate the quantities ${L}_{AA}$, ${L}_{BB}$ and ${M}$, we need to compute (\ref{LAA1}) and (\ref{M1}). To this end, we solve the radial equation~(\ref{radial}) numerically on a two-dimensional parameter grid. Specifically, the frequency $\omega$ is sampled uniformly over the interval \([10^{-3},300]\), with a step size of $10^{-2}$, while the orbital angular momentum quantum number $l$ ranges from $0$ to $70$.

\begin{figure}[h]
	\begin{center}
		\includegraphics[scale=0.4]{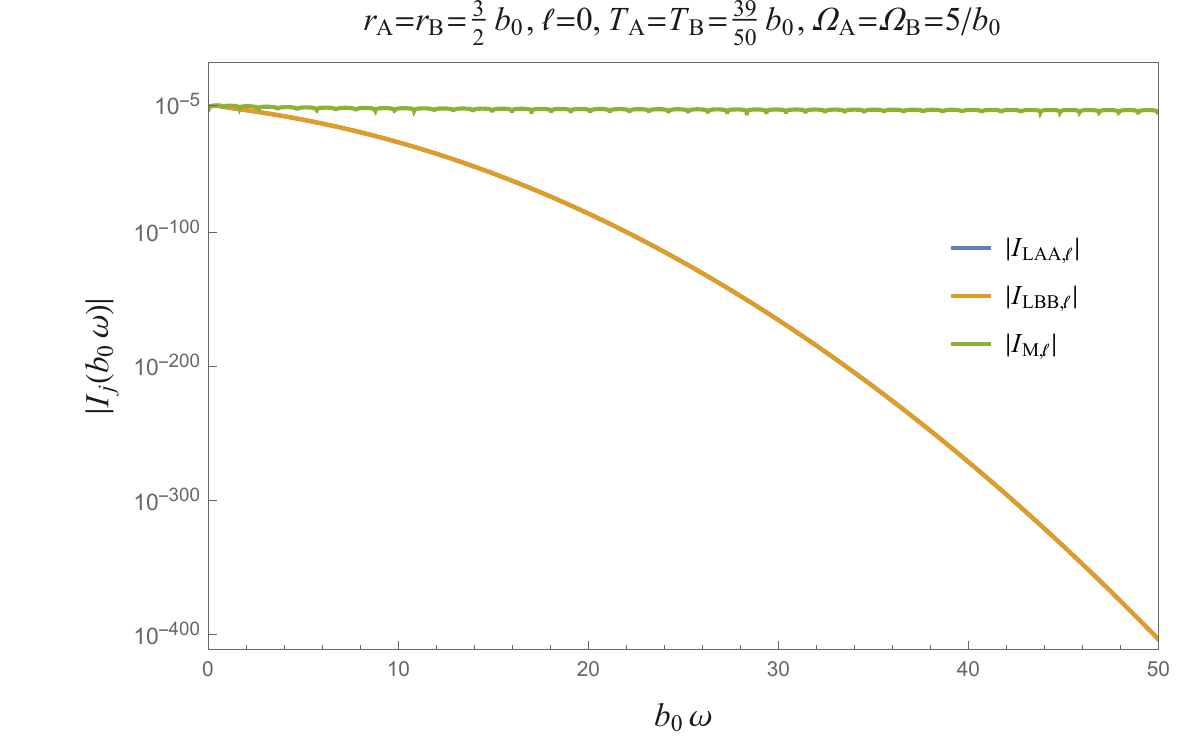}
	\end{center}
	\caption{The curves in this figure display the absolute values of $I_{\text{LAA},l}$, $I_{\text{LBB},l}$, and $I_{M,l}$  for $l=0$, $r_A=r_B=\frac{3}{2}b_0$, and the detector parameters $T=\frac{39}{50}b_0$ and $\Omega=5/b_0$. Curves $|I_{\text{LAA},l}|$ and $|I_{\text{LBB},l}|$ coincide.}
	\label{figure1}
\end{figure}

In Fig.\ref{figure1}, we plot the absolute values of $I_{\text{LAA},l}$, $I_{\text{LBB},l}$, and $I_{M,l}$, as defined by (\ref{LAA1}) and (\ref{M1}), for $l=0$, $r_A=r_B=\frac{3}{2}b_0$, and the detector parameters $T=\frac{39}{50}b_0$ and $\Omega=5/b_0$. As shown in Fig.\ref{figure1}, both $|I_{\text{LAA},l}|$ and $|I_{\text{LBB},l}|$ decay rapidly with increasing \(\omega\), indicating that their integrals over \(\omega\) converge rapidly. 

\begin{figure}[htbp]
	\centering
	\subfigure[]{
		\includegraphics[width=0.30\textwidth]{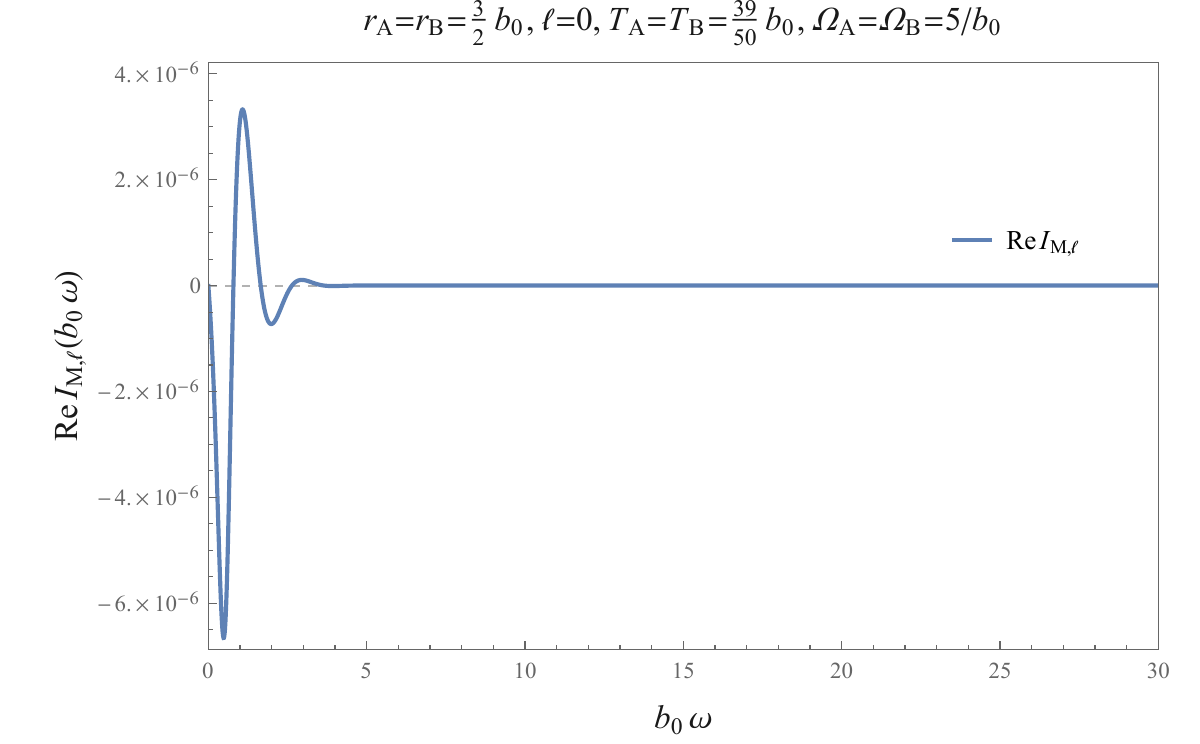}
		\label{figure2a}
	}
	\hfill
	\subfigure[]{
		\includegraphics[width=0.30\textwidth]{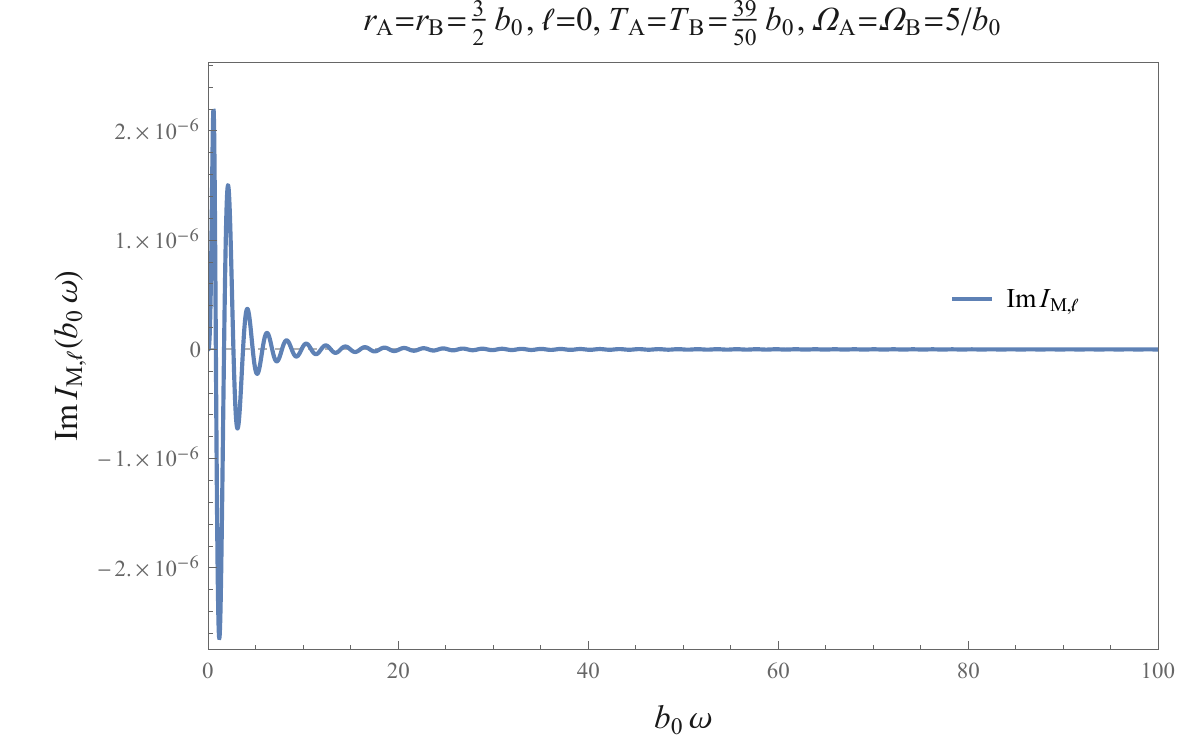}
		\label{figure2b}
	}
	\hfill
	\subfigure[]{
		\includegraphics[width=0.30\textwidth]{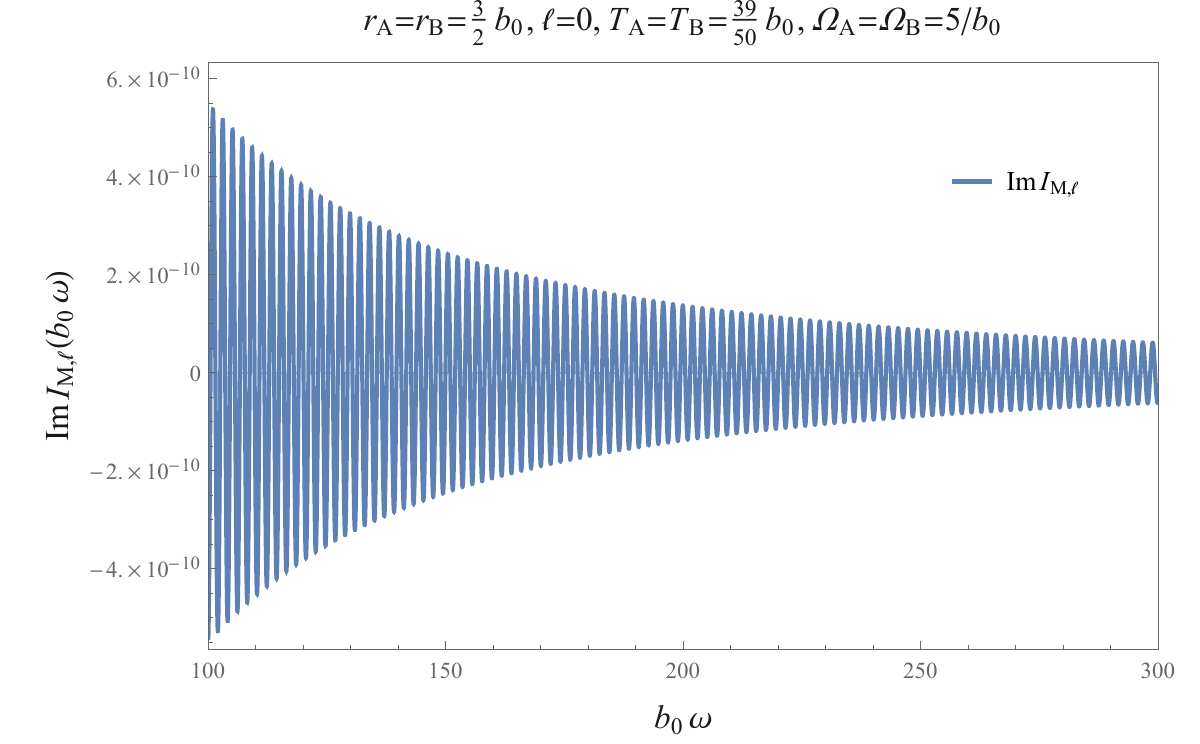}
		\label{figure2c}
	}
	\caption{Frequency dependence of the integrand $I_{M,l}$. Panel (a) shows its real part. Panels (b) and (c) show its imaginary part over $0\leq b_0\omega\leq100$ and $100\leq b_0\omega\leq300$, respectively.}
	\label{figure2}
\end{figure}

However, as shown in Fig.\ref{figure1}, $|I_{M,l}|$ decays relatively slowly as $\omega$ increases. To further investigate the convergence of the integral involving $I_{M,l}$, we plot its real and imaginary parts as functions of $\omega$ in Fig.\ref{figure2}. As shown in Fig.~\ref{figure2a}, the real part of $I_{M,l}$ exhibits a rapid decay with increasing $\omega$, indicating that the integration over $\omega$ converges rapidly. Figures~\ref{figure2b} and \ref{figure2c} show the imaginary part of $I_{M,l}$ over the frequency ranges $0 \leq b_0\omega \leq 100$ and $100 \leq b_0\omega \leq 300$, respectively. We observe that it exhibits slowly decaying oscillations as $\omega$ increases, resulting in a very slow convergence of the integral over $\omega$. We will address this issue later.

To facilitate the analysis of the convergence of the integral over $\omega$, we define
\begin{eqnarray}
	L_{\text{AA},l}(\omega)=\int_{0}^{\omega}I_{\text{LAA},l}(\omega_1)d\omega_1,\\
	L_{\text{BB},l}(\omega)=\int_{0}^{\omega}I_{\text{LBB},l}(\omega_1)d\omega_1,\\
	M_{l}(\omega)=\int_{0}^{\omega}I_{\text{M},l}(\omega_1)d\omega_1.
\end{eqnarray}

\begin{figure}[htbp]
	\centering
	\subfigure[]{
		\includegraphics[width=0.45\textwidth]{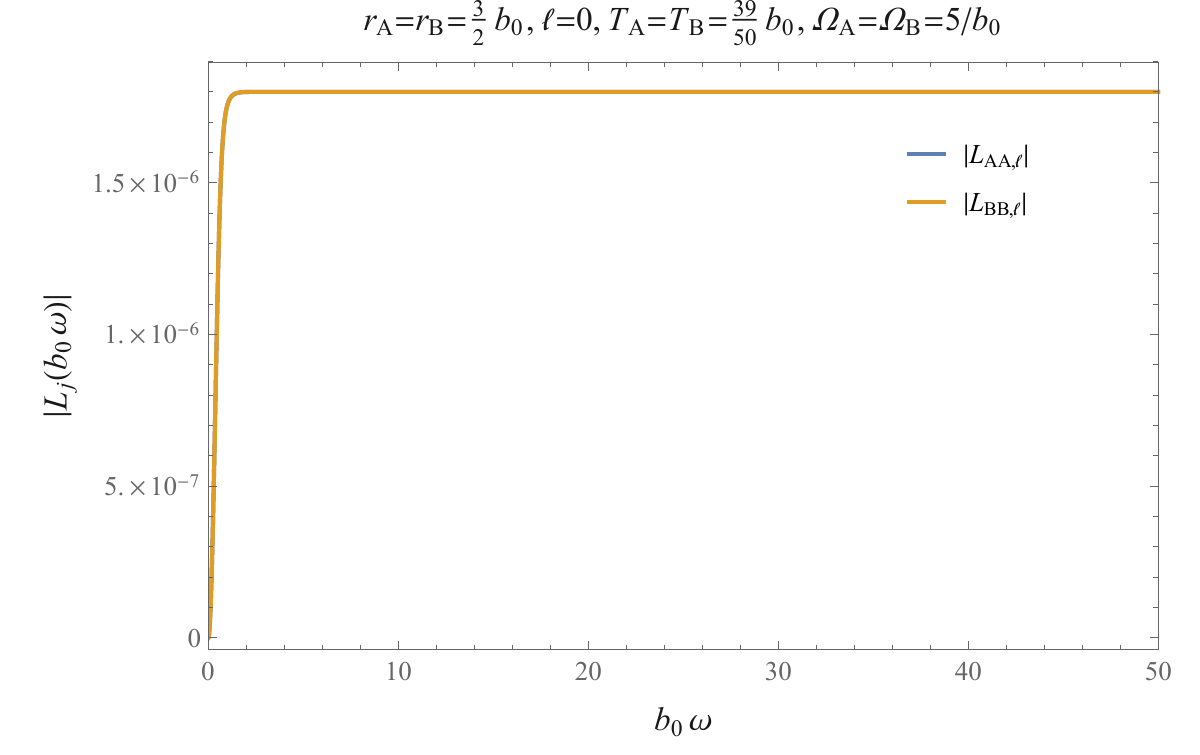}
		\label{figure3a}
	}
	\hfill
	\subfigure[]{
		\includegraphics[width=0.45\textwidth]{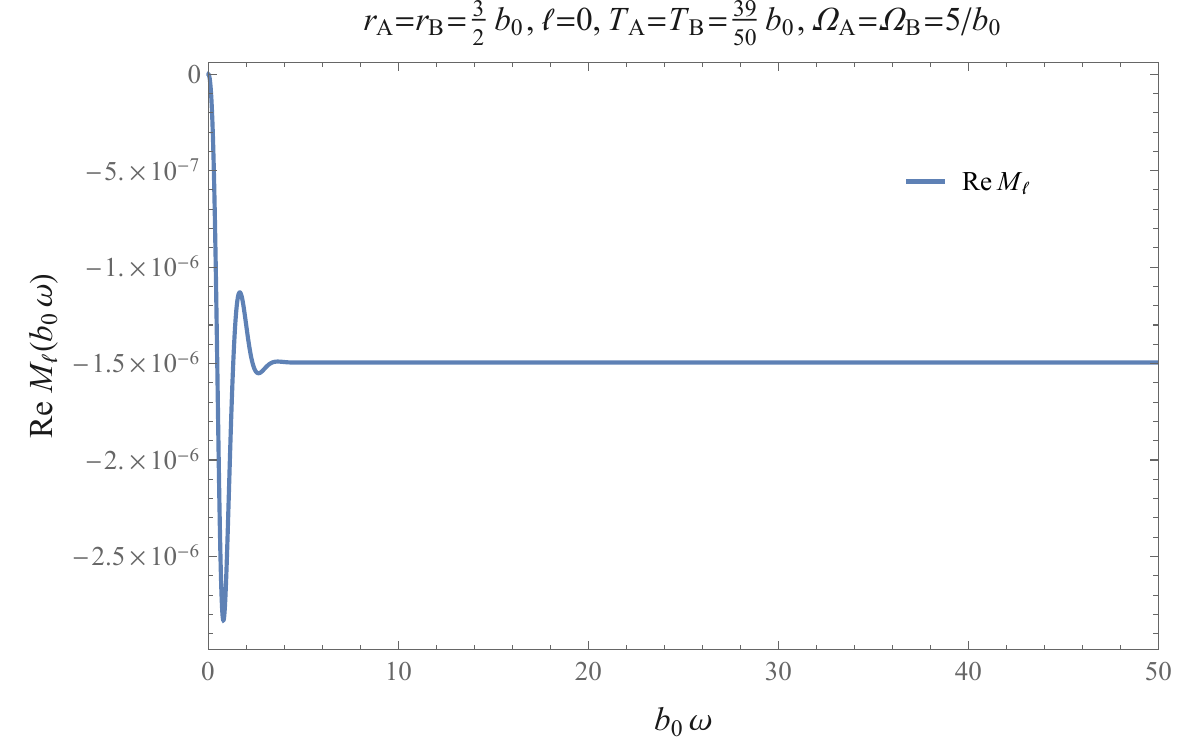}
		\label{figure3b}
	}
	
	\vspace{0.2cm}
	
	\subfigure[]{
		\includegraphics[width=0.45\textwidth]{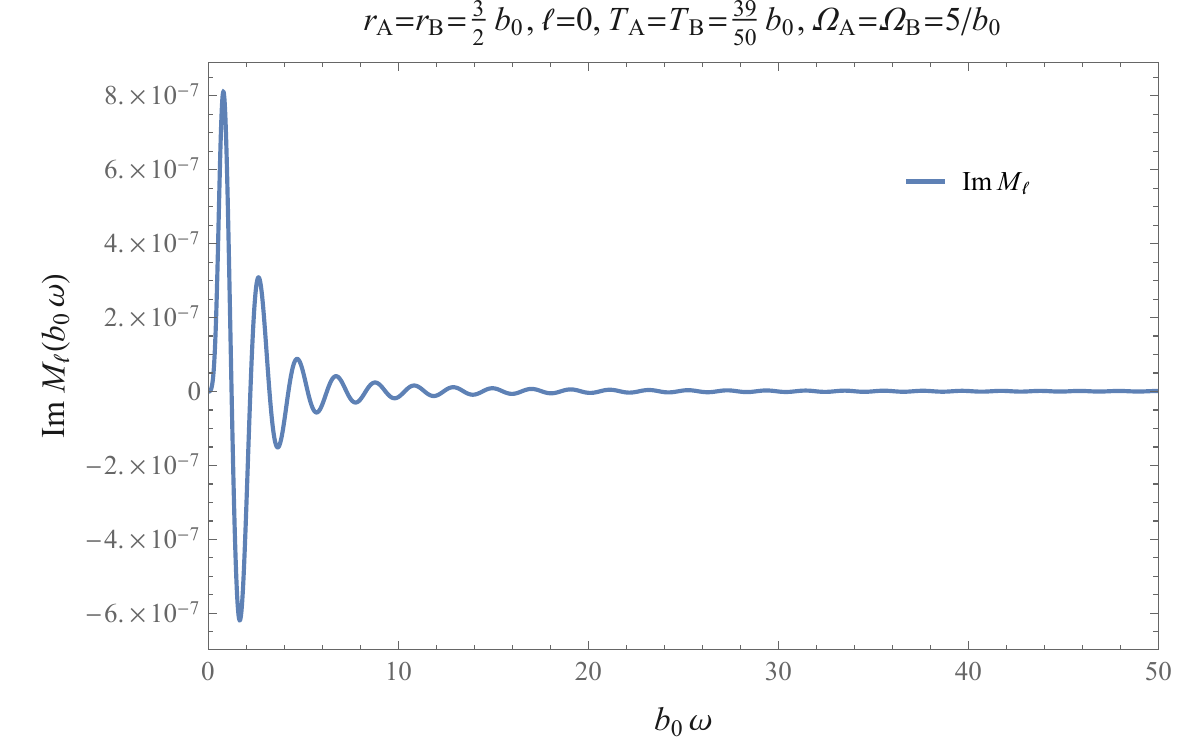}
		\label{figure3c}
	}
	\hfill
	\subfigure[]{
		\includegraphics[width=0.45\textwidth]{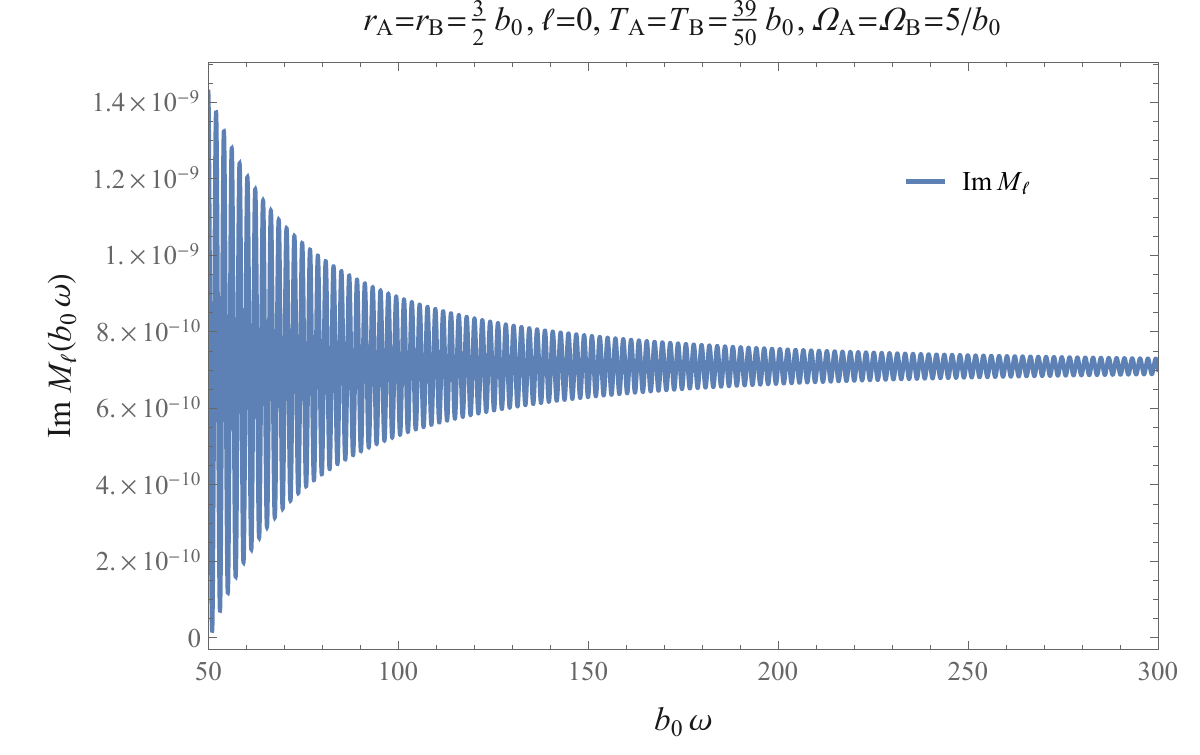}
		\label{figure3d}
	}
	\caption{Convergence behavior of the cumulative integrals as a 
		function of the upper integration limit $\omega$:
		(a) $L_{\text{AA},l}(\omega)$ and $L_{\text{BB},l}(\omega)$;
		(b) the real part of $M_l(\omega)$;
		(c) the imaginary part of $M_l(\omega)$;
		(d) the large-$\omega$ behavior of the imaginary part of 
		$M_l(\omega)$. Curves $|L_{\text{AA},l}(\omega)|$ and $|L_{\text{BB},l}(\omega)|$ coincide.}
	\label{figure3}
\end{figure}

In Fig.\ref{figure3}, we illustrate the convergence behavior of $L_{\text{AA},l}(\omega)$, $L_{\text{BB},l}(\omega)$, and the real and imaginary parts of $M_l(\omega)$ as $\omega$ increases. As shown in Figs.\ref{figure3a} and \ref{figure3b}, $L_{\text{AA},l}(\omega)$, $L_{\text{BB},l}(\omega)$, and the real part of $M_l(\omega)$ converge rapidly. In contrast, the imaginary part of $M_l(\omega)$ exhibits much slower convergence due to the slowly decaying oscillations of the imaginary part of the integrand $I_{\text{M},l}$. To better illustrate its convergence behavior, Figs.\ref{figure3c} and \ref{figure3d} show the imaginary part of  $M_l(\omega)$ over the frequency ranges $0 \leq b_0\omega \leq 50$ and $50 \leq b_0\omega \leq 300$, respectively.

Interestingly, we observe that the real and imaginary parts of $I_{\mathcal{M},\ell}(\omega)$ exhibit significantly different behaviors in the high-frequency regime. While the real part decays rapidly, the imaginary part exhibits slowly decaying oscillations. Following \cite{Caribe:2023fhr}, the different high-frequency behaviors of the real and imaginary parts of $I_{\text{M},l}$ can be understood analytically from (\ref{M1}). For the detector configurations considered in this work, we have $\Omega_A=\Omega_B=\Omega$ and $T_A=T_B=T$. Consequently, the coefficients of $G_{l\omega}(x_A,x_B)$ and $G_{l\omega}(x_B,x_A)$ in the parentheses of (\ref{M1}) are therefore identical, namely,
\begin{equation}
\begin{aligned}
&e^{-\frac{\mu_A^2T_A^2+\nu_B^2T_B^2}{4}}
\left(1-i\,\mathrm{erfi}
\left[\frac{\nu_BT_B-\mu_AT_A}{2\sqrt{2}}\right]\right)\\
={}&
e^{-\frac{\mu_B^2T_B^2+\nu_A^2T_A^2}{4}}
\left(1-i\,\mathrm{erfi}
\left[\frac{\nu_AT_A-\mu_BT_B}{2\sqrt{2}}\right]\right)\\
={}&
e^{-\frac{1}{2}(\Omega^2+\omega^2)T^2}
\left(1-i\,\mathrm{erfi}
\left[\frac{\omega T}{\sqrt{2}}\right]\right).
\end{aligned}
\end{equation}
Furthermore, since
\begin{equation}
G_{l\omega}(x_\mathrm{B},x_\mathrm{A})=G_{l\omega}^{*}(x_\mathrm{A},x_\mathrm{B}),
\end{equation}
the integrand $I_{\text{M},l}$ can be simplified to
\begin{equation}
I_{\text{M},l}
=-\frac{\lambda^2T^2}{16\pi\omega}
(2l+1)P_l(\cos\gamma)\text{Re}G_{l\omega}(x_\mathrm{A},x_\mathrm{B})e^{-\frac{1}{2}(\Omega^2+\omega^2)T^2}\left(1-i\mathrm{erfi}
\left[\frac{\omega T}{\sqrt{2}}\right]\right).
\label{M_simplified}
\end{equation}
Using the asymptotic expansion of the imaginary error function,
\begin{equation}
\mathrm{erfi}(x)\sim
\frac{e^{x^2}}{\sqrt{\pi}x},
\qquad x\rightarrow+\infty,
\end{equation}
we find that the exponential growth of $\mathrm{erfi}(\omega T/\sqrt{2})$ cancels the Gaussian
suppression $e^{-\omega^2T^2/2}$ in the imaginary part of (\ref{M_simplified}), while the real part retains this Gaussian suppression. Since the radial mode amplitudes remain bounded in the high-frequency limit for fixed $l$, we obtain
\begin{align}
	\text{Re}I_{\text{M},l}
	&=O\left(\frac{e^{-\omega^2T^2/2}}{\omega}\right),\\
	\text{Im}I_{\text{M},l}
	&=O\left(\frac{1}{\omega^2}\right).
\end{align}
This explains the rapid decay of the real part and the slowly decaying oscillations of the imaginary part observed in Fig.~\ref{figure2}.

The slowly decaying oscillations of $\text{Im}I_{\text{M},l}$ imply that merely extending the frequency range is not sufficient to reach the desired numerical accuracy within a computationally practical range. To accelerate the convergence of the frequency integral, we therefore employ the self-cancellation method introduced by Levi and Ori \cite{Levi:2015eea} and subsequently applied to the calculation of the renormalized stress-energy tensor \cite{Levi:2016paz}. 

For each angular mode $l$, we define the cumulative integral
\begin{equation}
\text{Im}M_l(\omega)
=\int_0^\omega d\omega'\text{Im}I_{\text{M},l}(\omega').
\end{equation}
In general, $M_l(\omega)$ may contain multiple oscillatory components with different characteristic wavelengths. To suppress an oscillatory component with wavelength $\lambda$, we introduce the self-cancellation operator
\begin{equation}
T_\lambda[\text{Im}M_l(\omega)]
=\frac{1}{2}\left[
\text{Im}M_l(\omega)+\text{Im}M_l\left(\omega+\frac{\lambda}{2}\right)
\right].
\end{equation}
Since the corresponding oscillatory contributions are approximately opposite in phase, their average effectively suppresses the oscillation.

To account for multiple oscillatory components, we successively apply the self-cancellation operators with a sequence of characteristic wavelengths $\{\lambda_1,\lambda_2,\ldots,\lambda_N\}$, such that
\begin{equation}
T^*[\text{Im}M_l(\omega)]
=T_{\lambda_N}\cdots T_{\lambda_2}
T_{\lambda_1}[\text{Im}M_l(\omega)].
\end{equation}
In our numerical implementation, the characteristic wavelength is determined automatically at each iteration by estimating the mean separation between successive extrema of the remaining oscillations, which corresponds approximately to half of the characteristic wavelength.

Since the original integral is convergent, the self-cancellation procedure preserves its limiting value,
\begin{equation}
\lim_{\omega\to\infty}T^*[\text{Im}M_l(\omega)]
=\lim_{\omega\to\infty}\text{Im}M_l(\omega).
\end{equation}

\begin{figure}[h]
	\begin{center}
		\includegraphics[scale=0.4]{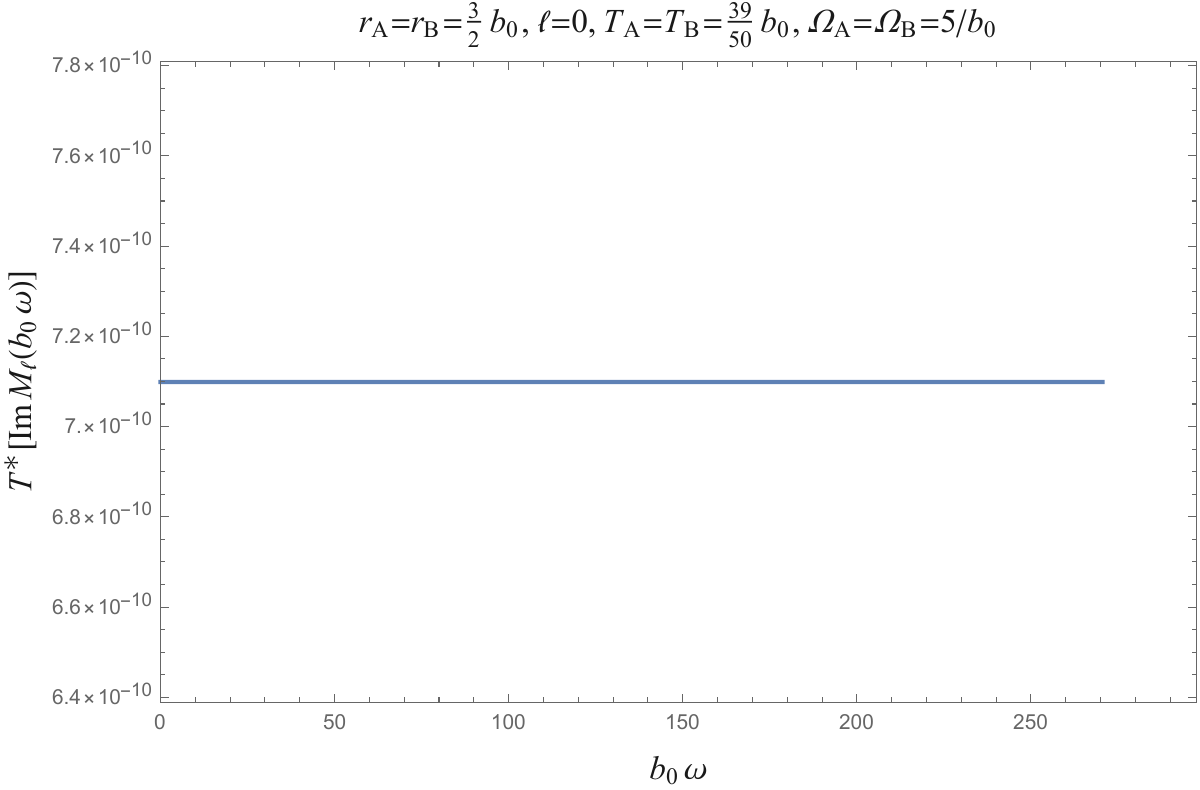}
	\end{center}
	\caption{The curve in this figure displays the values of $T^*[\text{Im}M_l(\omega)]$ for $l=0$, $r_A=r_B=\frac{3}{2}b_0$, and the detector parameters $T=\frac{39}{50}b_0$ and $\Omega=5/b_0$.}
	\label{figure4}
\end{figure}
In Fig.\ref{figure4}, we present the results obtained after applying the self-cancellation procedure. We find that $T^*[\text{Im}M_l(\omega)]$ rapidly approaches a constant value as $b_0\omega$ increases.

\begin{figure}[h]
	\begin{center}
		\includegraphics[scale=0.4]{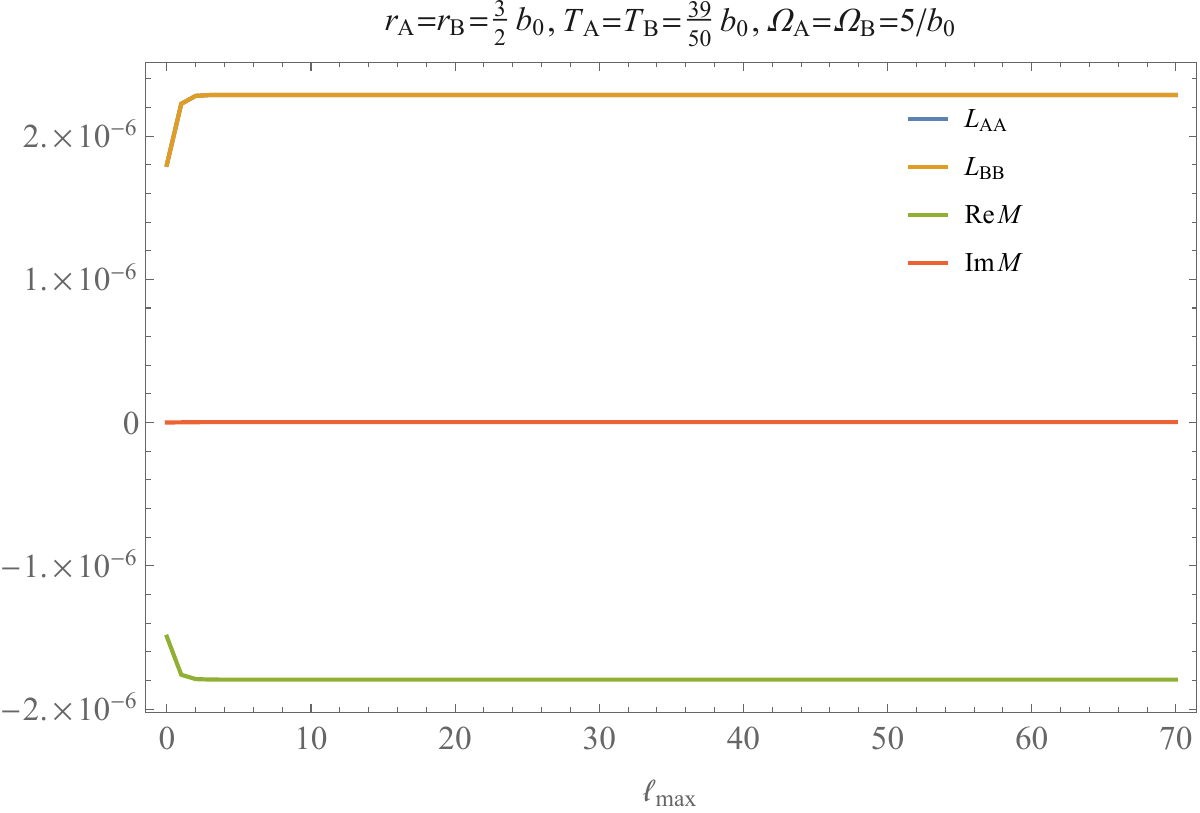}
	\end{center}
\caption{Convergence of the partial sums $L_{AA}$, $L_{BB}$, $\text{Re}M$, and $\text{Im}M$ as functions of the angular momentum cutoff $l_{\max}$ for $r_A=r_B=\frac{3}{2}b_0$ and the detector parameters $T=\frac{39}{50}b_0$ and $\Omega=5/b_0$. Curves $L_{AA}$ and $L_{BB}$ coincide.}
\label{figure5}
\end{figure}

Having obtained $L_{AA,l}$, $L_{BB,l}$, $\text{Re}M_l$, and $\text{Im}M_l$ for each fixed angular mode $l$, we next examine the convergence of the sums over $l$. To this end, we define the partial sums
\begin{align}
	L_{AA}(l_{\max})
	&=\sum_{l=0}^{l_{\max}}L_{AA,l},\\
	L_{BB}(l_{\max})
	&=\sum_{l=0}^{l_{\max}}L_{BB,l},\\
	\text{Re}M(l_{\max})
	&=\sum_{l=0}^{l_{\max}}\text{Re}M_l,\\
	\text{Im}M(l_{\max})
	&=\sum_{l=0}^{l_{\max}}\text{Im}M_l.
\end{align}
In our numerical calculations, we include angular modes ranging from $l=0$ to $l=70$. In Fig.\ref{figure5}, we illustrate the dependence of these four partial sums on the angular momentum cutoff $l_{\max}$. As can be seen, all four quantities approach constant values as $l_{\max}$ increases, indicating the convergence of the angular mode sums.

Having checked the convergence of the mode sums, we now investigate how these quantities vary with the radial coordinate $r$ in the symmetric configuration, where the two detectors are located on opposite sides of the wormhole throat with $r_A=r_B=r$. To facilitate a comparison with the Minkowski vacuum, we define the proper spatial separation $D$ between the two detectors as
\begin{equation}
D = 2\int_{b_0}^{r}\frac{dr'}{\sqrt{1-b_0/r'}}.
\end{equation}

\begin{figure*}[htbp]
	\centering
	\includegraphics[width=0.49\textwidth]{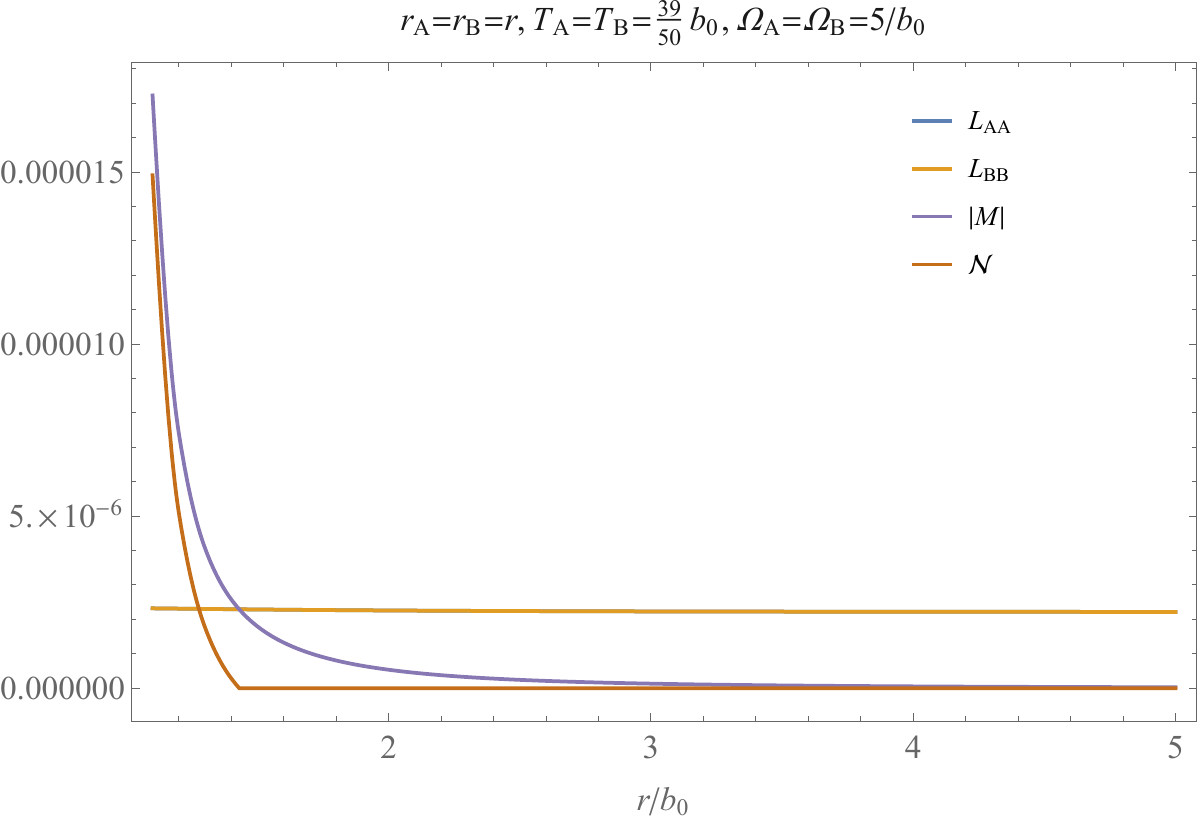}\hfill
	\includegraphics[width=0.49\textwidth]{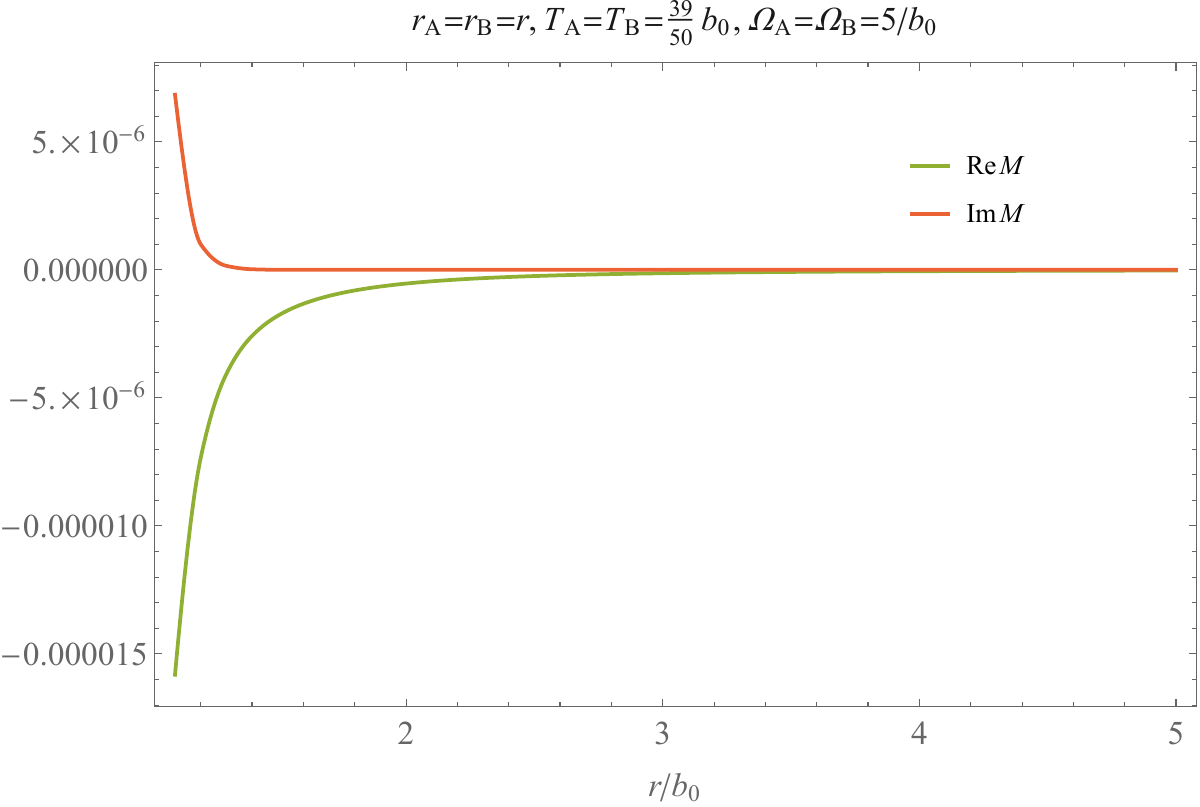}
	\caption{Radial dependence of the detector responses in the symmetric configuration with $T=39b_0/50$ and $\Omega=5/b_0$. The left panel shows the local excitation probabilities $L_{AA}$ and $L_{BB}$, the magnitude $|M|$ of the nonlocal amplitude, and the negativity $\mathcal N$. The two local responses $L_{AA}$ and $L_{BB}$ overlap. The right panel shows the real and imaginary parts of $M$.}
	\label{figure6}
\end{figure*}

In the symmetric configuration, reflection symmetry gives $L_{AA}=L_{BB}$. As shown in the left panel of Fig.\ref{figure6}, the local responses vary only weakly with $r$, whereas $|M|$ decreases rapidly. The leading-order negativity vanishes once $|M|$ falls to or below $L_{AA}$.

The right panel of Fig.\ref{figure6} shows that the imaginary part decreases in magnitude much faster than the real part. Near the radius at which the negativity vanishes, we thus find $|M|\simeq|\text{Re}M|$. To assess the roles of entanglement harvesting and field-mediated communication, we decompose the Wightman function into its symmetric and antisymmetric parts~\cite{Tjoa:2021roz,Caribe:2023fhr},
\begin{equation}
\begin{aligned}
W^+(x,x')&=\frac{1}{2}\langle\{\hat\phi(x),\hat\phi(x')\}\rangle
=\text{Re}W(x,x'),\\
W^-(x,x')&=\frac{1}{2}\langle[\hat\phi(x),\hat\phi(x')]\rangle
=i\text{Im}W(x,x').
\end{aligned}
\end{equation}
We write $M=M^++M^-$, where $M^\pm$ is obtained by replacing $W$ with $W^\pm$ in (\ref{M1o}). To clarify the relation between $M^\pm$ and the real and imaginary parts of $M$, we return to (\ref{M1}). Using $T_A=T_B=T$, $\Omega_A=\Omega_B=\Omega$ and $G_{l\omega}(x_B,x_A)=G_{l\omega}^*(x_A,x_B)$, (\ref{M1}) can be simplified to
\begin{eqnarray}
M&=&-\sum_{l=0}^{\infty}\int_0^\infty
\frac{d\omega}{\omega}
\frac{\lambda_A\lambda_BT^2}{16\pi}
(2l+1)P_l(\cos\gamma)
\nonumber\\
&&\times e^{-\frac{1}{2}(\Omega^2+\omega^2)T^2}
\left(1-i\,\mathrm{erfi}
\left[\frac{\omega T}{\sqrt{2}}\right]\right)
\nonumber\\
&&\times\text{Re}G_{l\omega}(x_A,x_B).
\label{M2}
\end{eqnarray}
To identify the contributions from the symmetric and antisymmetric parts of the Wightman function, we use the following integral representation,
\begin{equation}
1-i\,\mathrm{erfi}
\left(\frac{\omega T}{\sqrt{2}}\right) ={}\frac{2}{\sqrt{\pi}}e^{\frac{\omega^2T^2}{2}}
\int_0^\infty du e^{-u^2}e^{-i\sqrt{2}\omega Tu}.
\label{erfi}
\end{equation}
Interchanging the two arguments of the Wightman function reverses the sign of the frequency in its temporal phase and complex conjugates the spatial mode functions. Since the spatial factor in (\ref{M2}) is real, the corresponding change in (\ref{erfi}) is simply
\begin{equation}
e^{-i\sqrt{2}\omega Tu}
\longrightarrow e^{i\sqrt{2}\omega Tu}.
\end{equation}
Therefore, the symmetric and antisymmetric parts of the Wightman function correspond to
\begin{equation}
\begin{aligned}
W^+:\quad
e^{-i\sqrt{2}\omega Tu}
&\longrightarrow
\cos(\sqrt{2}\omega Tu),\\
W^-:\quad
e^{-i\sqrt{2}\omega Tu}
&\longrightarrow
-i\sin(\sqrt{2}\omega Tu).
\end{aligned}
\end{equation}
Since all the remaining factors in (\ref{M2}) are real, we obtain
\begin{equation}
M^+=\text{Re}M,\qquad
M^-=i\text{Im}M.
\end{equation}
Thus, in the present setup, the real part of $M$ is associated with the harvesting of preexisting entanglement from the quantum field, whereas its imaginary part is associated with field-mediated communication between the two detectors \cite{Tjoa:2021roz,Caribe:2023fhr}.

\begin{figure}[!htbp]
	\centering
	\includegraphics[scale=0.4]{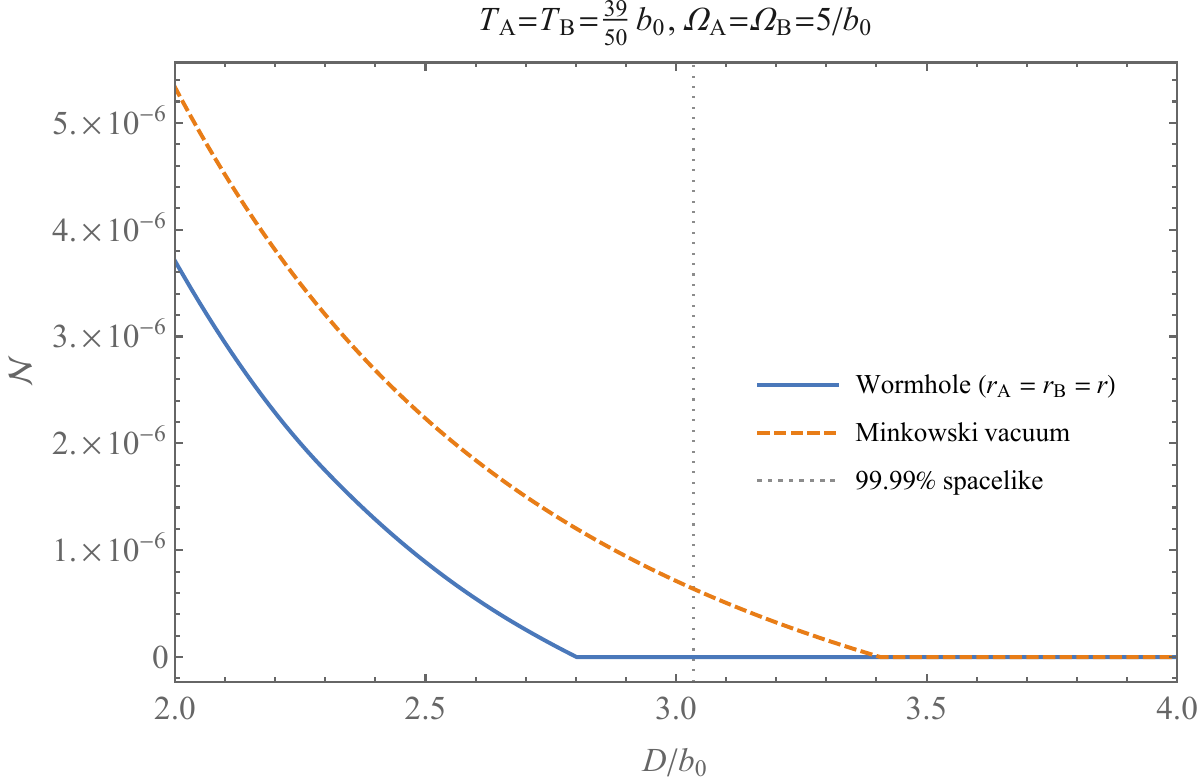}
	\caption{Negativity as a function of the proper separation $D/b_0$ for detectors placed symmetrically across the wormhole throat and for inertial detectors in the Minkowski vacuum. In both cases, $T=39b_0/50$ and $\Omega=5/b_0$. The dotted line marks $\mathcal R_{\mathrm{sp}}=99.99\%$.}
	\label{figure7}
\end{figure}

In Fig.\ref{figure7}, we compare the negativity $\mathcal{N}$ in the symmetric wormhole configuration with that in the Minkowski vacuum as a function of the proper separation $D$ between the two detectors, keeping the detector parameters identical in both spacetimes.

As shown in Fig.\ref{figure7}, the negativity decreases monotonically with increasing proper separation in both spacetimes and eventually vanishes beyond a critical separation $D_c$. For the detector parameters considered here, the negativity in the wormhole spacetime is smaller than that in Minkowski spacetime at the same proper separation whenever the latter is nonzero. These results indicate that, in the symmetric configuration considered here, the wormhole geometry suppresses both the amount of entanglement acquired by the detectors and the maximum separation over which they can become entangled.

To further investigate the origin of the entanglement acquired by the two detectors, we now examine the respective roles of the preexisting entanglement of the quantum field and field-mediated communication. As discussed above, the former is associated with the anticommutator of the field operators, while the latter is associated with their commutator. Following \cite{Tjoa:2021roz,Caribe:2023fhr}, we introduce two quantities, $\mathcal{N}^{+}$ and
$\mathcal{N}^{-}$, by retaining only $M^{+}$ and $M^{-}$, respectively, in the expression for the
negativity, while keeping the local terms $L_{AA}$ and $L_{BB}$ unchanged. Thus, they are given by
\begin{equation}
\mathcal{N}^{\pm}
=\max\left\{0,
\sqrt{\left(\frac{L_{AA}-L_{BB}}{2}\right)^2
	+|M^{\pm}|^2}
-\frac{L_{AA}+L_{BB}}{2}
\right\}.
\label{Npm}
\end{equation}
Here, $\mathcal{N}^{+}$ characterizes the ability of the detectors to harvest preexisting entanglement from the quantum field, whereas $\mathcal{N}^{-}$ characterizes the ability of field-mediated communication to generate entanglement between the detectors. Since the negativity depends nonlinearly on $M$, these two quantities are generally nonadditive, i.e., $\mathcal{N}\neq\mathcal{N}^{+}+\mathcal{N}^{-}$. 

For the symmetric configuration considered here, we have $L_{AA}=L_{BB}$. Furthermore, using the
relations $M^{+}=\text{Re}M$ and $M^{-}=i\text{Im}M$ derived above, (\ref{Npm}) reduces to
\begin{eqnarray}
\mathcal{N}^{+}
&=&\max\left\{0,|\text{Re}M|-L_{AA}\right\},
\label{Nplus}\\
\mathcal{N}^{-}
&=&\max\left\{0,|\text{Im}M|-L_{AA}\right\}.
\label{Nminus}
\end{eqnarray}
\begin{figure*}[htbp]
	\centering
	\subfigure[]{
		\includegraphics[width=0.48\textwidth]{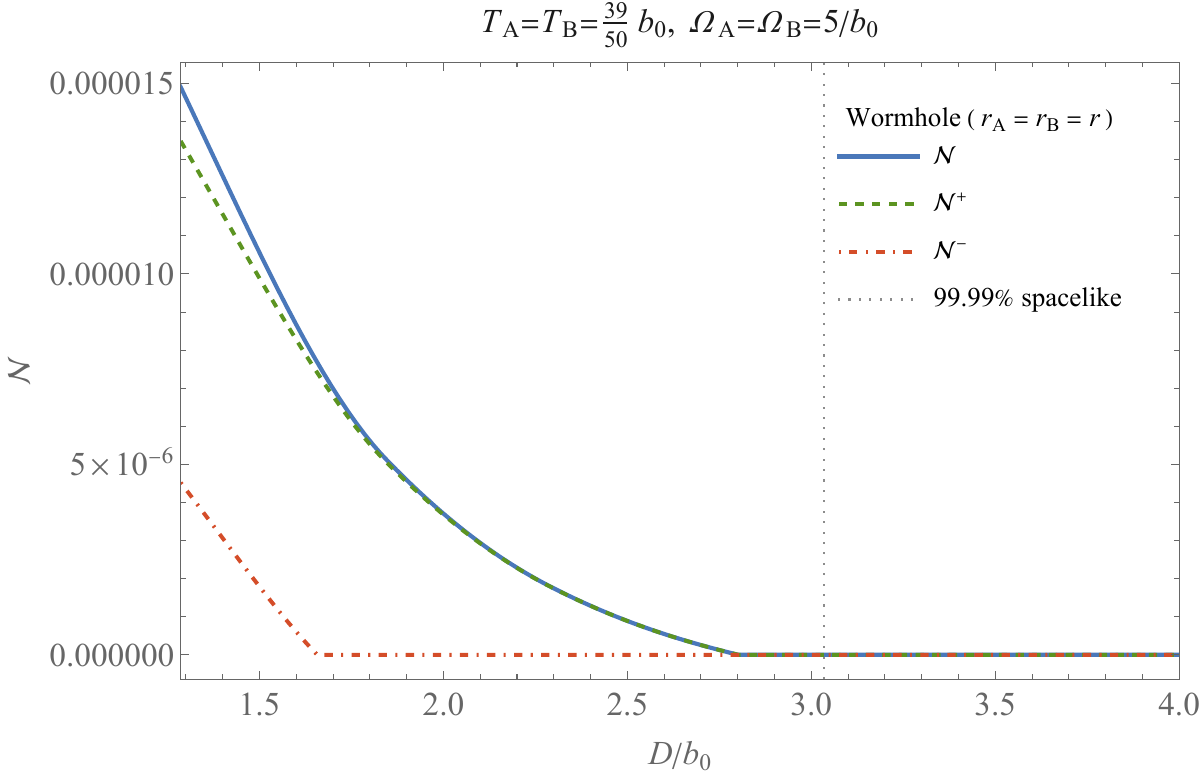}
		\label{figure8a}
	}
	\hfill
	\subfigure[]{
		\includegraphics[width=0.48\textwidth]{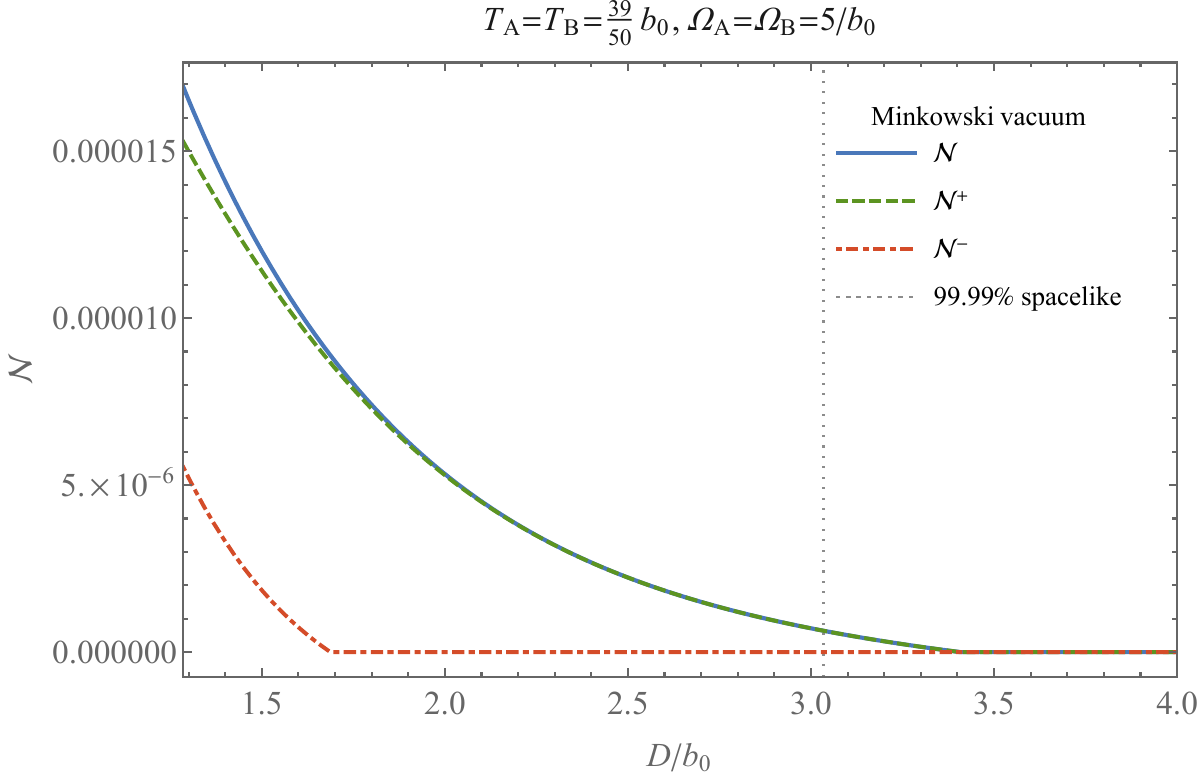}
		\label{figure8b}
	}
	\caption{The negativity $\mathcal{N}$, $\mathcal{N}^{+}$, and $\mathcal{N}^{-}$ as functions of the dimensionless proper separation $D/b_0$ in (a) the wormhole vacuum with the symmetric configuration $r_A=r_B=r$ and (b) the Minkowski vacuum. The detector parameters are $T_A=T_B=\frac{39}{50}b_0$ and $\Omega_A=\Omega_B=5/b_0$. The vertical dotted lines indicate the separation at which $99.99\%$ of the total Gaussian switching weight lies in the spacelike-separated region.}
	\label{figure8}
\end{figure*}
In Fig.\ref{figure8}, we present $\mathcal{N}$, $\mathcal{N}^{+}$, and $\mathcal{N}^{-}$ as functions of the proper separation $D$ in both the wormhole and Minkowski spacetimes.

As shown in Figs.\ref{figure8a} and \ref{figure8b}, at small separations, both $\mathcal{N}^{+}$ and $\mathcal{N}^{-}$ are nonzero, indicating that both the preexisting field entanglement and field-mediated communication can contribute to the entanglement acquired by the detectors. However,
$\mathcal{N}^{+}$ is considerably larger than $\mathcal{N}^{-}$ throughout this region. As $D$ increases, $\mathcal{N}^{-}$ decreases more rapidly in both spacetimes. Meanwhile, the curves of $\mathcal{N}^{+}$ and $\mathcal{N}$ become nearly indistinguishable as the separation increases. This suggests that the entanglement acquired by the detectors at sufficiently large separations is predominantly harvested from the preexisting entanglement of the quantum field.

Furthermore, by comparing Figs.\ref{figure8a} and \ref{figure8b}, we find that the maximum proper
separation for which $\mathcal{N}^{+}$ remains nonzero is smaller in the wormhole spacetime than
in Minkowski spacetime. This result further demonstrates that, for the symmetric configuration and detector parameters considered here, the wormhole geometry suppresses the ability of the detectors to harvest preexisting vacuum entanglement.

To investigate how the above results depend on the detector parameters, ‌we now consider the second set of parameters in (\ref{symmetric parameter}).
\begin{figure*}[htbp]
	\centering
	\subfigure[]{
		\includegraphics[width=0.48\textwidth]{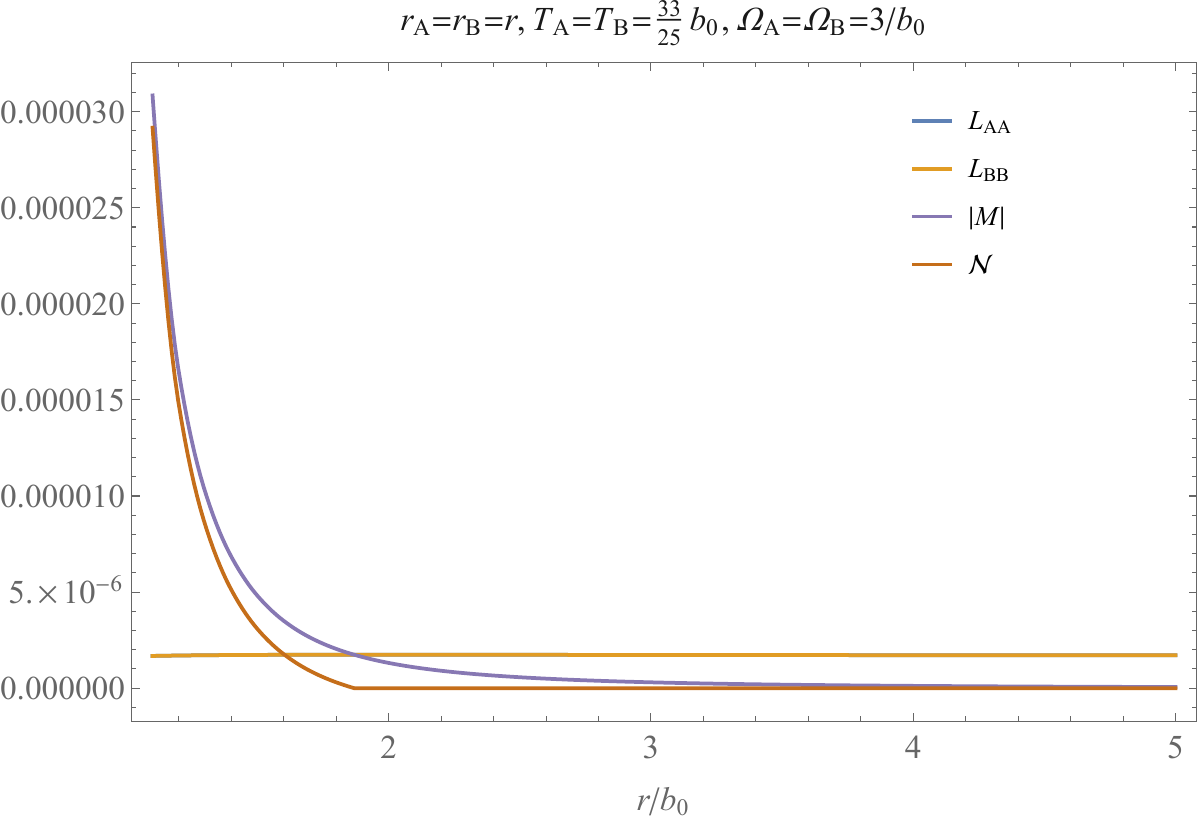}
		\label{figure9a}
	}
	\hfill
	\subfigure[]{
		\includegraphics[width=0.48\textwidth]{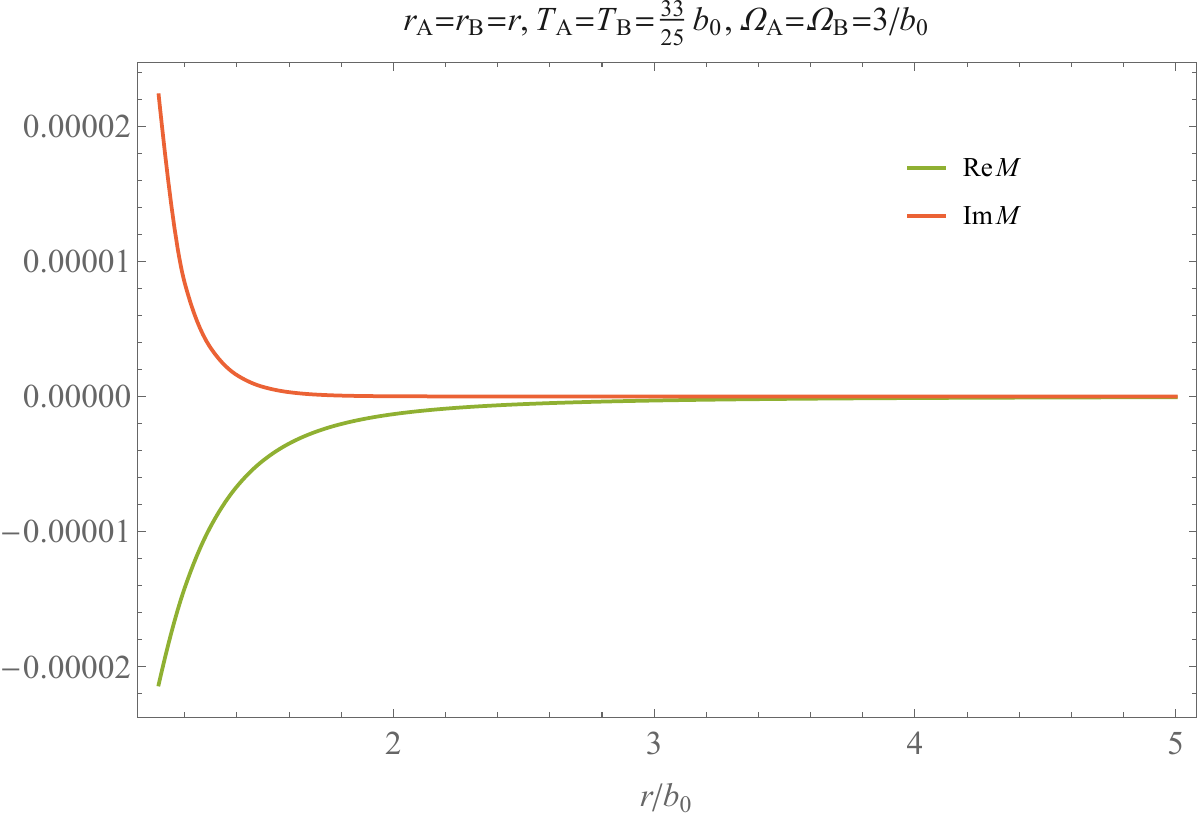}
		\label{figure9b}
	}
	\caption{(a) The local terms $L_{AA}$ and $L_{BB}$, the magnitude of the nonlocal term $|M|$, and the negativity $\mathcal{N}$ as functions of $r/b_0$. (b) The real and imaginary parts of $M$ as functions of $r/b_0$. The detectors are symmetrically located on opposite sides of the wormhole throat, with $r_A=r_B=r$, $T_A=T_B=\frac{33}{25}b_0$, and $\Omega_A=\Omega_B=3/b_0$.
	}
	\label{figure9}
\end{figure*}

As shown in Fig.\ref{figure9a}, the local terms $L_{AA}$ and $L_{BB}$ coincide and remain nearly
constant over the entire radial range considered, whereas $|M|$ decreases rapidly as the detectors
move away from the throat. Consequently, the negativity decreases with increasing $r$ and eventually vanishes when $|M|$ falls below the local noise level.

An interesting difference from the previous case can be observed in Fig.\ref{figure9b}. At small separations, the magnitudes of the real and imaginary parts of $M$ are now comparable, suggesting a more pronounced influence of field-mediated communication. Nevertheless, $|\text{Im}M|$ decreases much more rapidly than $|\text{Re}M|$ as the separation increases, and the nonlocal term is again dominated by its real part at sufficiently large separations.

\begin{figure}[htbp]
	\centering
	\includegraphics[width=0.4\linewidth]{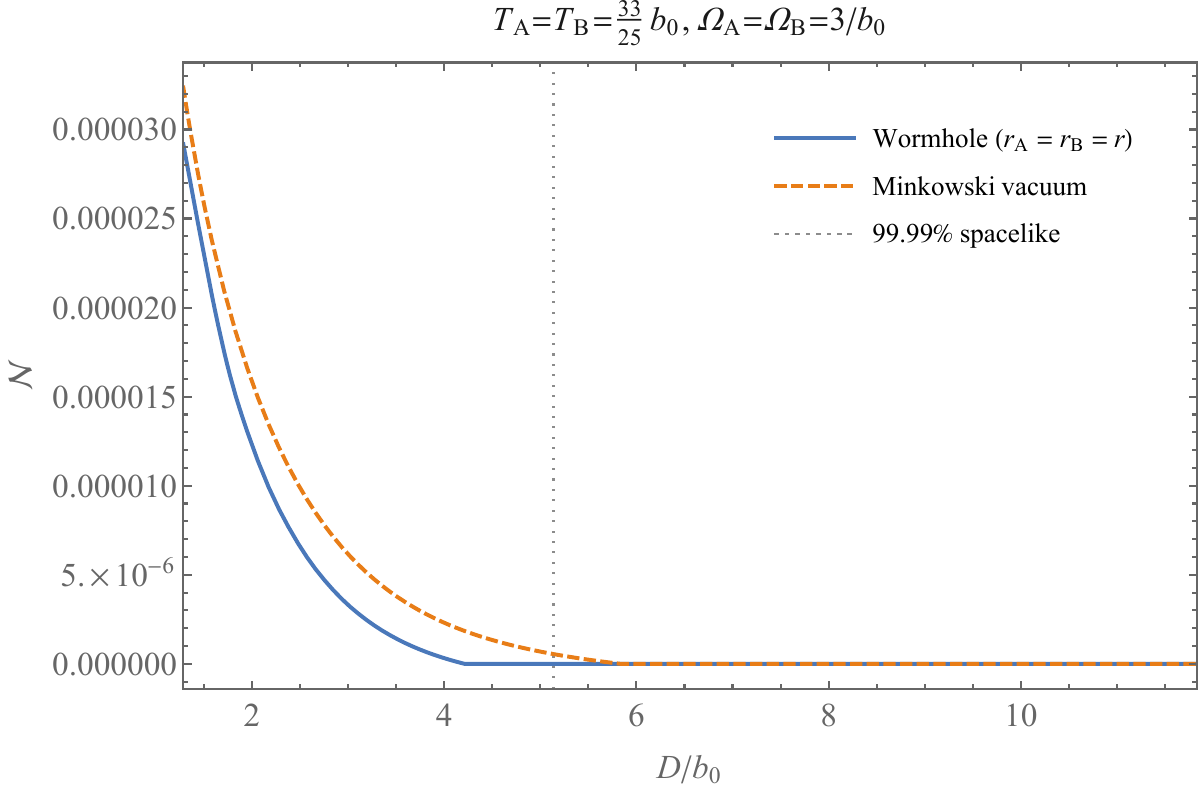}
	\caption{Comparison of the negativity $\mathcal{N}$ as a function of the dimensionless proper separation $D/b_0$ between the symmetric wormhole configuration and the Minkowski vacuum. The detector parameters are $T_A=T_B=\frac{33}{25}b_0$ and $\Omega_A=\Omega_B=3/b_0$. The vertical dotted line marks the proper separation at which $99.99\%$ of the total Gaussian switching weight lies in the spacelike-separated region.}
	\label{figure10}
\end{figure}

In Fig.\ref{figure10}, we compare the negativity in the wormhole spacetime with that in the Minkowski vacuum for the same detector parameters and proper separation. Compared with Fig.\ref{figure7}, the maximum separation over which the detectors can become entangled increases in both spacetimes. However, the negativity in the wormhole spacetime remains smaller than that in Minkowski spacetime at the same proper separation whenever the latter is nonzero. 

\begin{figure*}[htbp]
	\centering
	\subfigure[]{
		\includegraphics[width=0.48\textwidth]{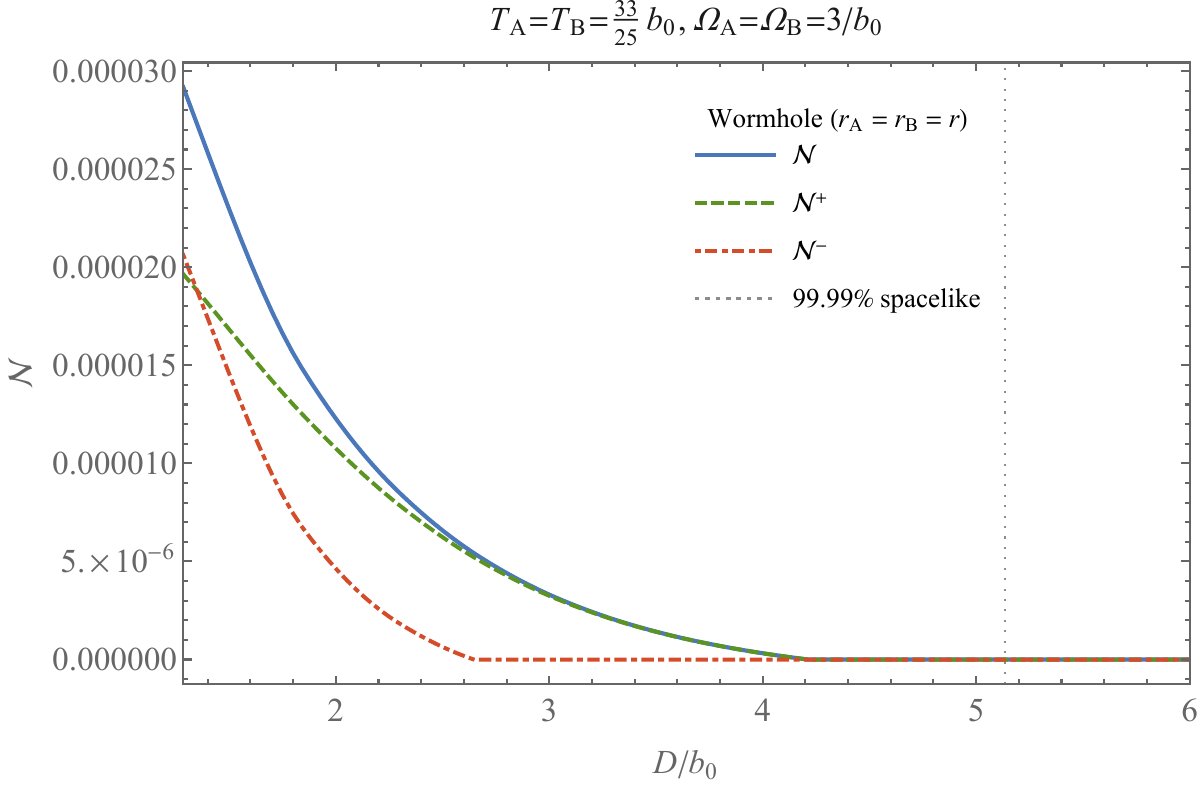}
		\label{figure11a}
	}
	\hfill
	\subfigure[]{
		\includegraphics[width=0.48\textwidth]{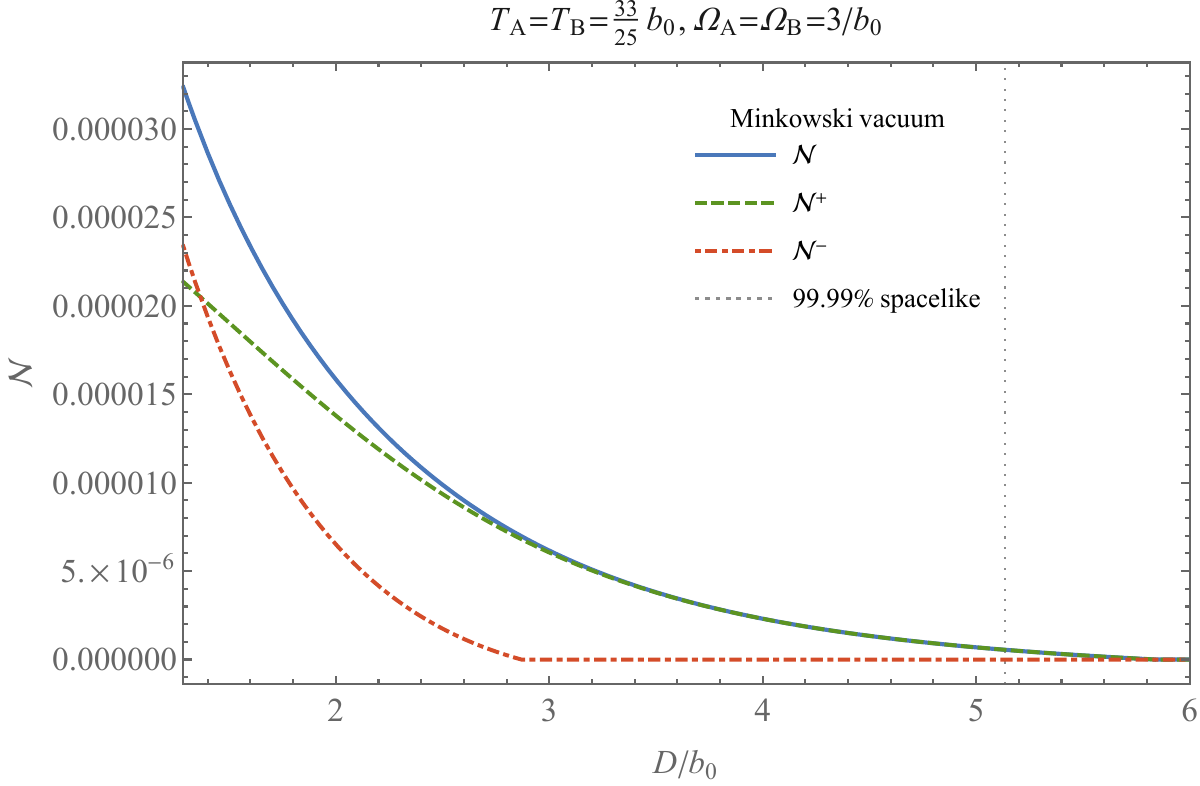}
		\label{figure11b}
	}
	\caption{The negativity $\mathcal{N}$, $\mathcal{N}^{+}$, and $\mathcal{N}^{-}$ as functions of $D/b_0$ in (a) the symmetric wormhole configuration and (b) the Minkowski vacuum. The detector parameters are $T_A=T_B=\frac{33}{25}b_0$ and $\Omega_A=\Omega_B=3/b_0$. The vertical dotted line marks the proper separation at which $99.99\%$ of the total Gaussian switching weight lies in the spacelike-separated region.
	}
	\label{figure11}
\end{figure*}

To further examine the role of field-mediated communication, we plot $\mathcal{N}$, $\mathcal{N}^{+}$, and $\mathcal{N}^{-}$ in Fig.\ref{figure11}. Compared with Fig.\ref{figure8},
$\mathcal{N}^{-}$ becomes more significant at small separations in both spacetimes. In particular, $\mathcal{N}^{-}$ and $\mathcal{N}^{+}$ are comparable at small separations. As the proper separation increases, $\mathcal{N}^{-}$ decreases rapidly and eventually vanishes, while $\mathcal{N}^{+}$ gradually approaches $\mathcal{N}$. The two curves become nearly indistinguishable. This behavior is consistent with that observed in Fig.~\ref{figure8} and indicates that the entanglement acquired at larger separations is predominantly harvested from the preexisting entanglement of the quantum field. More importantly, the maximum separation for which $\mathcal{N}^{+}$ remains nonzero is again smaller in the wormhole spacetime than in Minkowski spacetime. Thus, the suppression of vacuum entanglement harvesting by the wormhole geometry persists when the detector parameters are varied.

\begin{figure*}[htbp]
	\centering
	\subfigure[]{
		\includegraphics[width=0.48\textwidth]{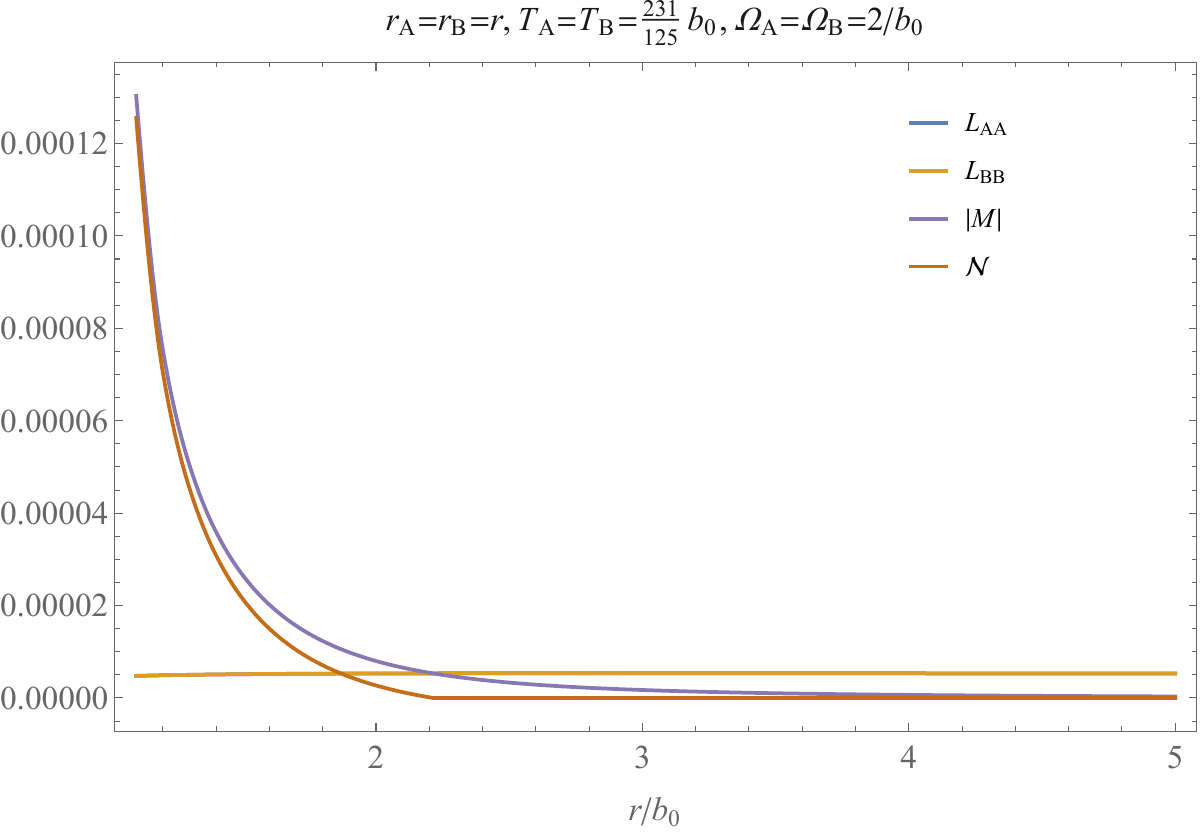}
		\label{figure12a}
	}
	\hfill
	\subfigure[]{
		\includegraphics[width=0.48\textwidth]{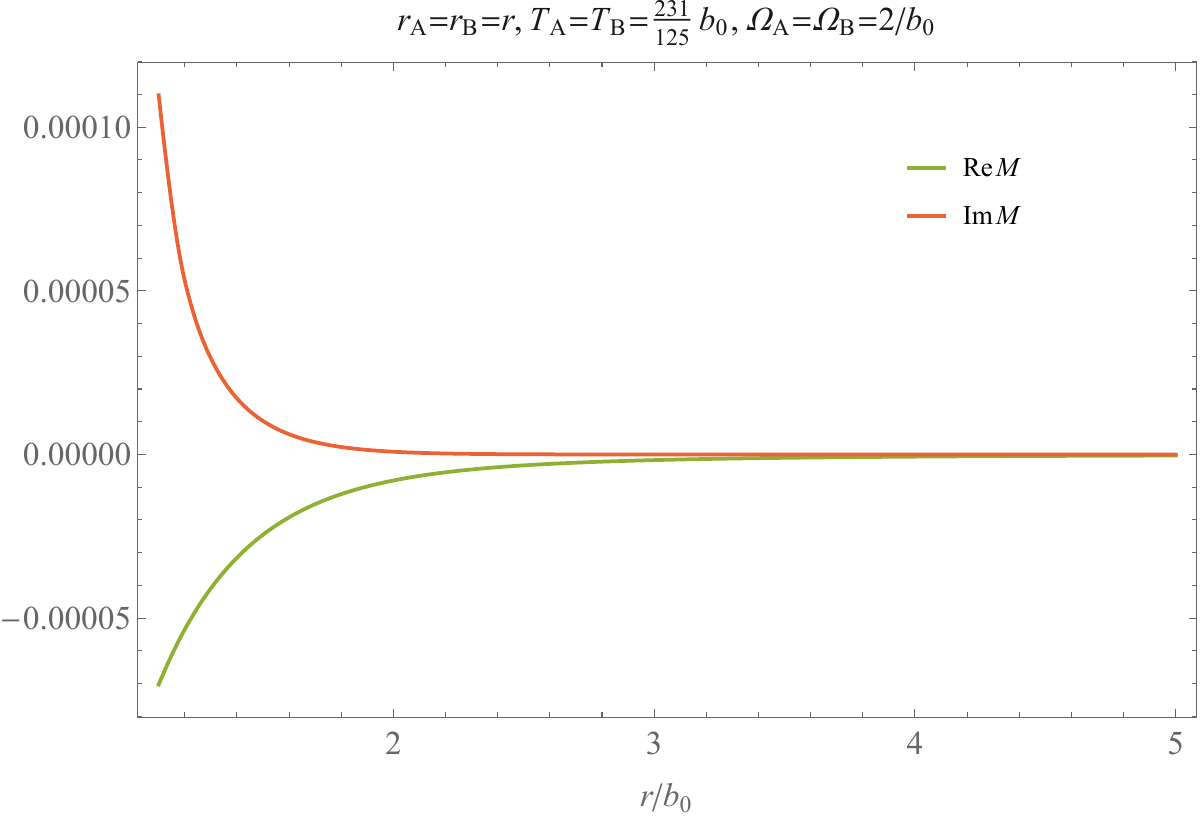}
		\label{figure12b}
	}
	\caption{(a) The local terms $L_{AA}$ and $L_{BB}$, the magnitude of the nonlocal term $|M|$, and the negativity $\mathcal{N}$ as functions of $r/b_0$. (b) The real and imaginary parts of $M$ as functions of $r/b_0$. The detector parameters are $r_A=r_B=r$, $T_A=T_B=\frac{231}{125}b_0$, and $\Omega_A=\Omega_B=2/b_0$.}
	\label{figure12}
\end{figure*}
Finally, we consider the third set of detector parameters in (\ref{symmetric parameter}). As shown in Fig.\ref{figure12a}, the radial dependence of the local and nonlocal terms is qualitatively similar to that observed in the previous two cases. However, both the magnitude of the nonlocal term and the negativity increase considerably at small separations. A particularly interesting feature can be observed in Fig.\ref{figure12b}. At the smallest separation considered,
$|\text{Im}M|$ exceeds $|\text{Re}M|$ by a considerably larger margin than in the previous case,
suggesting a more pronounced influence of field-mediated communication. Moreover, the range of separations over which $|\text{Im}M|$ exceeds $|\text{Re}M|$ is also extended. As the separation increases, $|\text{Im}M|$ decreases more rapidly than $|\text{Re}M|$, and the real part of $M$ eventually becomes dominant.

\begin{figure}[htbp]
	\centering
	\includegraphics[width=0.4\linewidth]{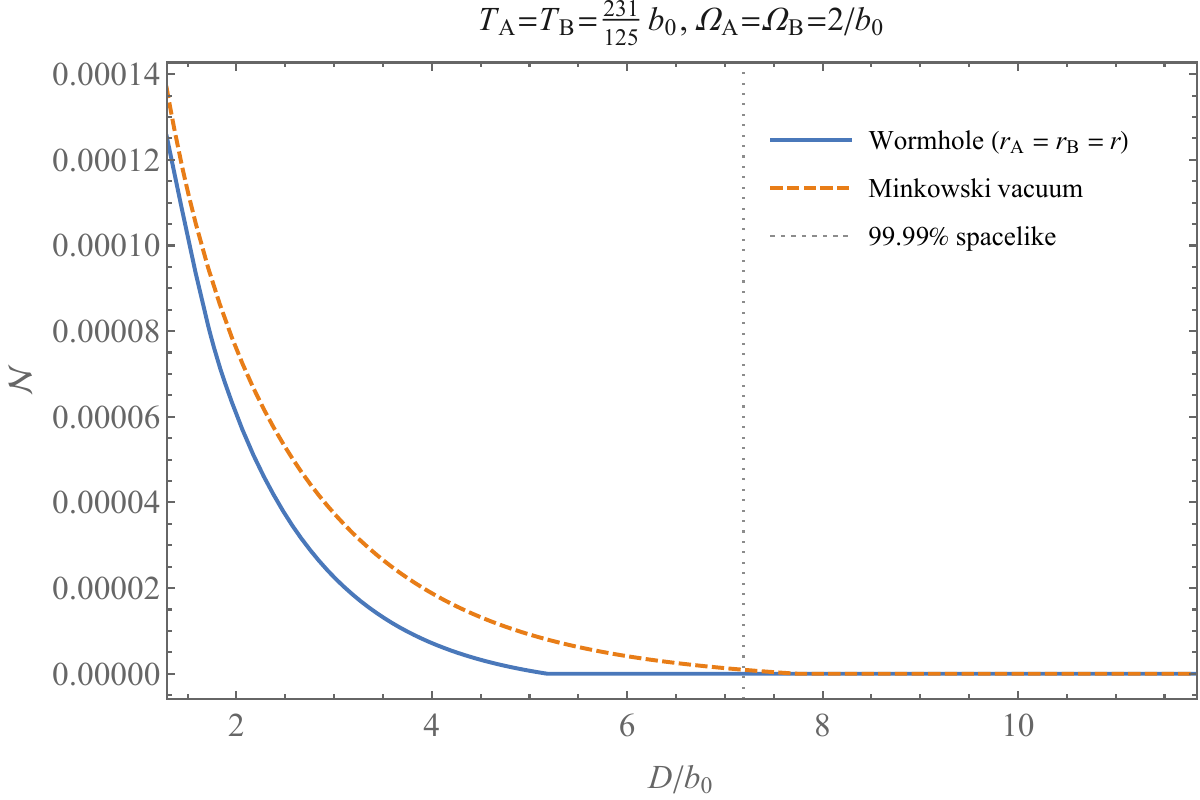}
	\caption{ Comparison of the negativity $\mathcal{N}$ as a function of the dimensionless proper separation $D/b_0$ between the symmetric wormhole configuration and the Minkowski vacuum. The detector parameters are $T_A=T_B=\frac{231}{125}b_0$ and $\Omega_A=\Omega_B=2/b_0$. The vertical dotted line marks the proper separation at which $99.99\%$ of the total Gaussian switching weight lies in the spacelike-separated region.}
	\label{figure13}
\end{figure}

In Fig.\ref{figure13}, we compare the negativity in the wormhole spacetime with that in the
Minkowski vacuum under the same detector parameters. The maximum separation over which the detectors can become entangled further increases in both spacetimes. Meanwhile, the difference between the two critical separations becomes even more pronounced than in the previous two cases. 

\begin{figure*}[htbp]
	\centering
	\subfigure[]{
		\includegraphics[width=0.48\textwidth]{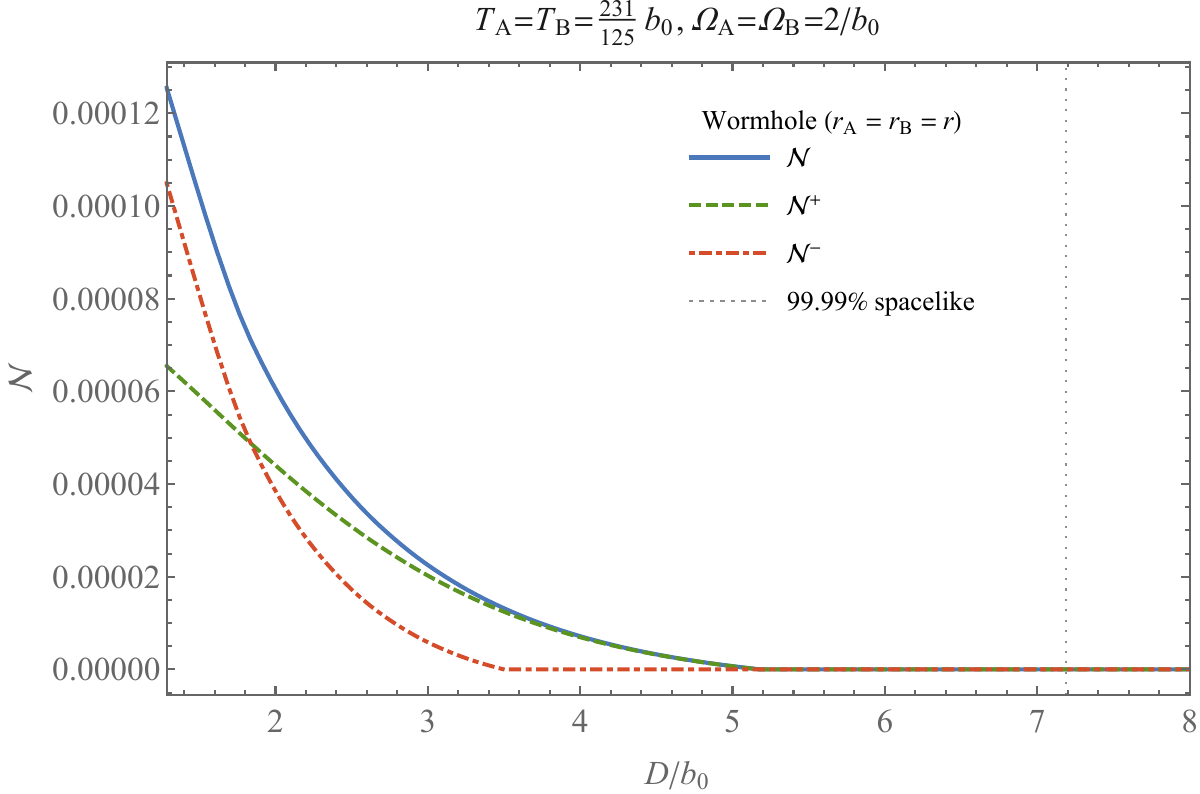}
		\label{figure14a}
	}
	\hfill
	\subfigure[]{
		\includegraphics[width=0.48\textwidth]{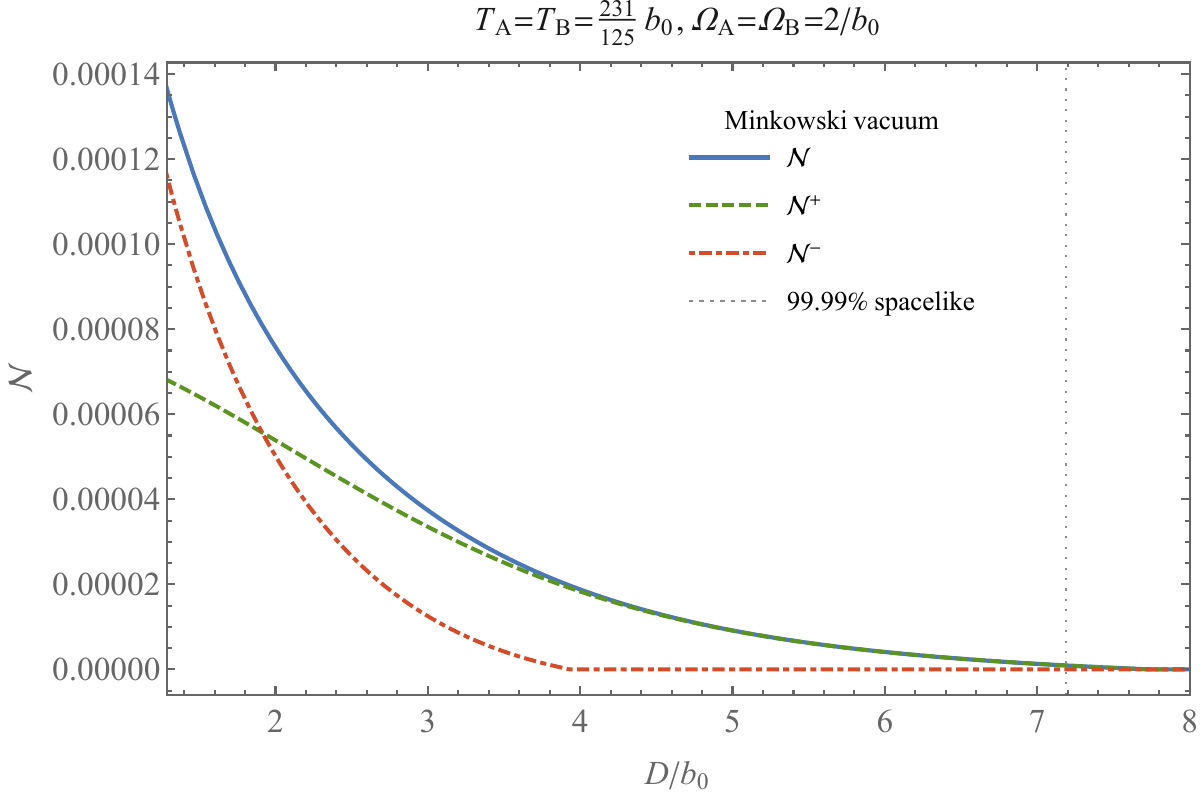}
		\label{figure14b}
	}
	\caption{The negativity $\mathcal{N}$, $\mathcal{N}^{+}$, and $\mathcal{N}^{-}$ as functions of $D/b_0$ in (a) the symmetric wormhole configuration and (b) the Minkowski vacuum. The detector parameters are $T_A=T_B=\frac{231}{125}b_0$ and $\Omega_A=\Omega_B=2/b_0$. In both panels, the vertical dotted line marks the proper separation at which $99.99\%$ of the total Gaussian switching weight lies in the spacelike-separated region.}
	\label{figure14}
\end{figure*}

In Fig.\ref{figure14}, we further investigate the respective roles of vacuum entanglement harvesting and field-mediated communication by examining $\mathcal{N}^{+}$ and $\mathcal{N}^{-}$. An interesting feature shared by both spacetimes is that $\mathcal{N}^{-}$ exceeds $\mathcal{N}^{+}$ at sufficiently small separations. This indicates that field-mediated communication can play a dominant role in the generation of detector entanglement in this regime. As the proper separation increases, $\mathcal{N}^{-}$ decreases more rapidly than $\mathcal{N}^{+}$, leading to a crossover between the two curves. Beyond this crossover, $\mathcal{N}^{+}$ becomes increasingly dominant, while $\mathcal{N}^{-}$ eventually vanishes.
Furthermore, $\mathcal{N}^{+}$ becomes nearly indistinguishable from $\mathcal{N}$ at larger separations, indicating that the acquired entanglement is predominantly harvested from the preexisting entanglement of the quantum field. Similar to the previous two cases, the maximum
separation for which $\mathcal{N}^{+}$ remains nonzero is considerably smaller in the wormhole
spacetime than in Minkowski spacetime. This confirms that the suppression of vacuum entanglement harvesting persists for the third set of detector parameters.

Several common features emerge from the three sets of detector parameters considered above. First, the relative importance of field-mediated communication at small separations increases as we move from the first to the third parameter set. In particular, the relation between
$\mathcal{N}^{+}$ and $\mathcal{N}^{-}$ at the smallest separation considered changes
from $\mathcal{N}^{+}>\mathcal{N}^{-}$ to $\mathcal{N}^{+}\simeq\mathcal{N}^{-}$ and eventually to $\mathcal{N}^{+}<\mathcal{N}^{-}$. At larger separations, however, the acquired entanglement is consistently dominated by the harvesting of preexisting vacuum entanglement. Second, for all three sets of detector parameters, the negativity in the symmetric wormhole configuration is consistently smaller than that in the Minkowski vacuum at the same proper separation whenever the latter is nonzero. Moreover, the maximum separation over which the detectors can become entangled is reduced by the presence of the wormhole. This reduction in range persists when only the
anticommutator contribution to the nonlocal amplitude is retained.

These results suggest that the wormhole geometry can significantly suppress the harvesting of vacuum entanglement by two detectors located symmetrically on opposite sides of the throat.

\subsection{Entanglement Harvesting in the Throat Configuration}

In the previous subsection, we found that the wormhole geometry suppresses both the amount and the range of entanglement harvesting in the symmetric configuration. It is therefore natural to ask whether this suppression persists when one of the detectors is placed at the wormhole throat.

To investigate this question, we fix detector $A$ at the throat and consider different radial positions of detector $B$ on one side of the wormhole, with both detectors remaining static in each configuration. The detector positions are thus given by
\begin{equation}
r_A=b_0,\qquad r_B=r>b_0.
\end{equation}
The proper separation between the two detectors is then given by
\begin{equation}
D=\int_{b_0}^{r}\frac{dr'}{\sqrt{1-b_0/r'}}.
\end{equation}

In this configuration, the local excitation probability $L_{AA}$ remains constant for a given set of detector parameters, while $L_{BB}$ and the nonlocal term $M$ depend on the radial position of detector $B$. We again compare our numerical results with those obtained in the Minkowski vacuum for the same detector parameters and proper separation.

\begin{figure*}[htbp]
	\centering
	\subfigure[]{
		\includegraphics[width=0.48\textwidth]{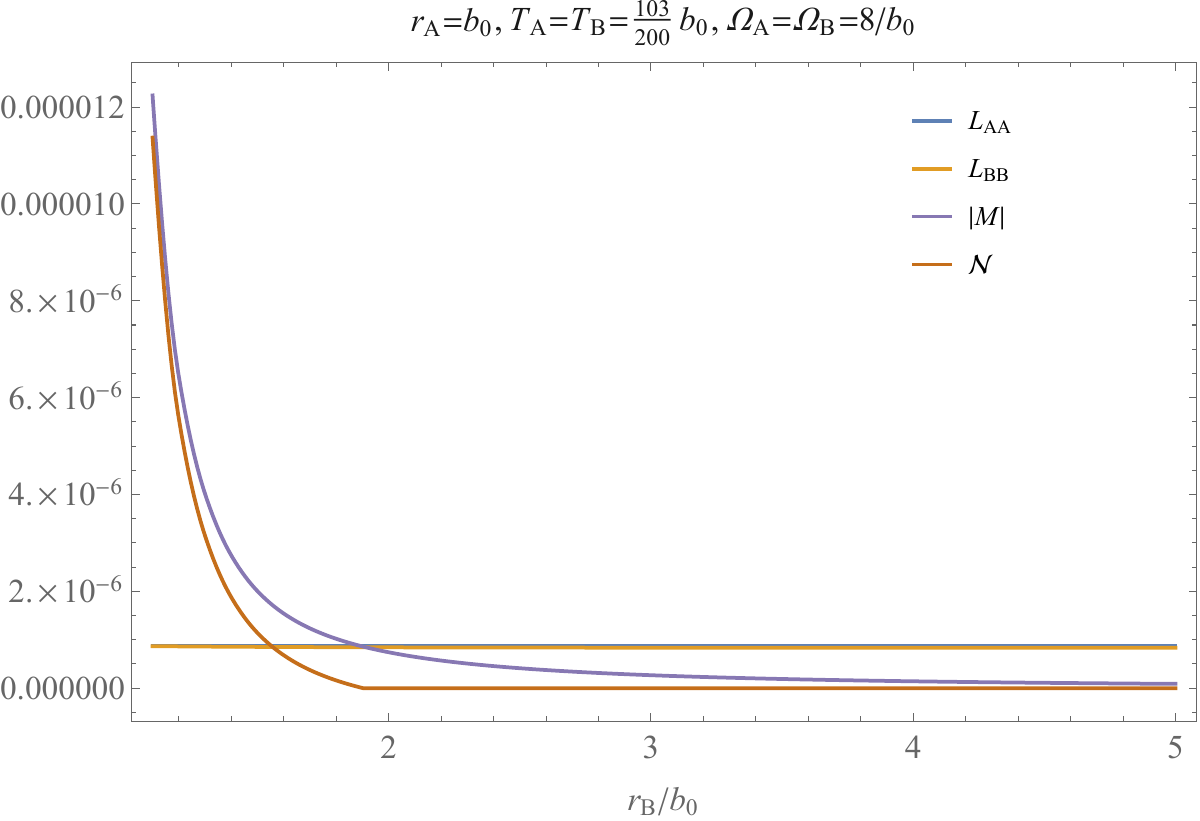}
		\label{figure15a}
	}
	\hfill
	\subfigure[]{
		\includegraphics[width=0.48\textwidth]{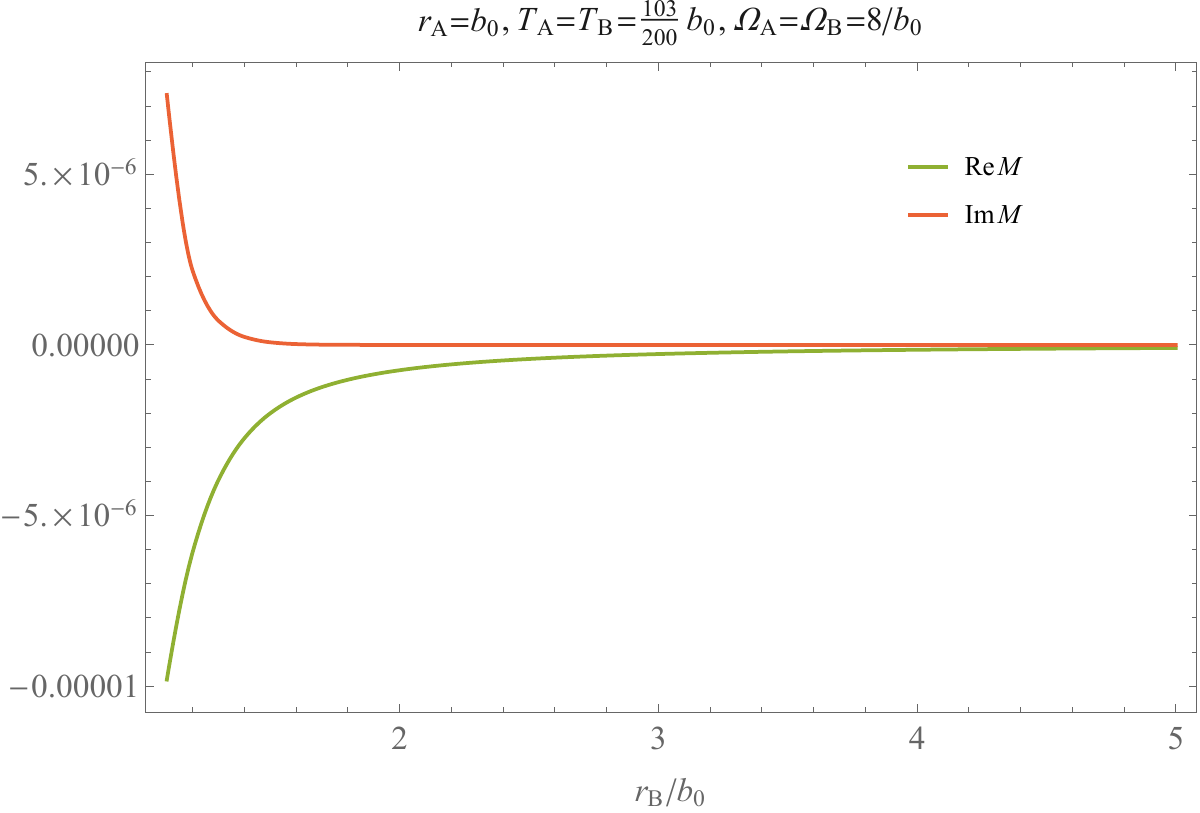}
		\label{figure15b}
	}
	\caption{(a) The local terms $L_{AA}$ and $L_{BB}$, the magnitude of the nonlocal term $|M|$, and the negativity $\mathcal{N}$ as functions of $r_B/b_0$. (b) The real and imaginary parts of $M$ as functions of $r_B/b_0$. Detector $A$ is fixed at the wormhole throat, $r_A=b_0$, and the detector parameters are $T_A=T_B=\frac{103}{200}b_0$ and $\Omega_A=\Omega_B=8/b_0$.}
	\label{figure15}
\end{figure*}

We start with the first set of parameters in (\ref{throat parameter}). In Fig.\ref{figure15a}, we present the dependence of $L_{AA}$, $L_{BB}$, $|M|$, and $\mathcal{N}$ on the radial position of detector $B$. Since detector $A$ is fixed at the wormhole throat, $L_{AA}$ remains constant throughout the entire radial range. Meanwhile, $L_{BB}$ exhibits only a weak dependence on $r_B$, and the two local terms are nearly indistinguishable on the scale of the figure. As detector $B$ is placed farther away from the throat, $|M|$ decreases rapidly, leading to a corresponding decrease in the negativity. The negativity eventually vanishes when $|M|$ falls below $\sqrt{L_{AA}L_{BB}}$. As shown in Fig.\ref{figure15b}, the real and imaginary parts of $M$ both approach zero as $r_B$ increases and $|\text{Im}M|$ decreases much more rapidly than $|\text{Re}M|$. Consequently, the nonlocal term is predominantly determined by its real part at sufficiently large separations.

\begin{figure}[htbp]
	\centering
	\includegraphics[width=0.4\linewidth]{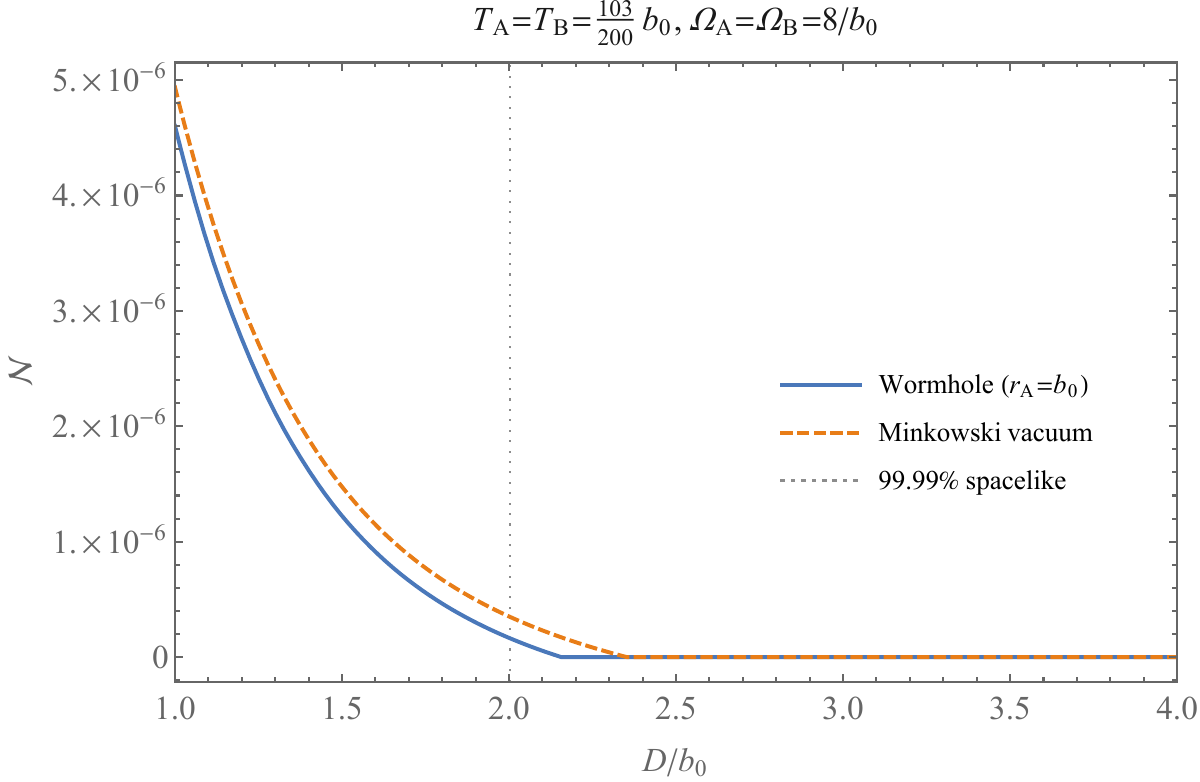}
	\caption{Comparison of the negativity $\mathcal{N}$ as a function of the dimensionless proper separation $D/b_0$ between the wormhole spacetime with detector $A$ fixed at the throat and the Minkowski vacuum. The detector parameters are $T_A=T_B=\frac{103}{200}b_0$ and $\Omega_A=\Omega_B=8/b_0$. The vertical dotted line marks the proper separation at which $99.99\%$ of the total Gaussian switching weight lies in the spacelike-separated region.}
	\label{figure16}
\end{figure}

In Fig.\ref{figure16}, we compare the negativity in the wormhole spacetime with that in the
Minkowski vacuum for the same detector parameters and proper separation. Similar to the symmetric configuration, the negativity in the wormhole spacetime is smaller than that in Minkowski spacetime at the same proper separation whenever the latter is nonzero. Thus, the suppression of
detector entanglement by the wormhole geometry persists when one of the detectors is located at the throat.

\begin{figure*}[htbp]
	\centering
	\subfigure[]{
		\includegraphics[width=0.48\textwidth]{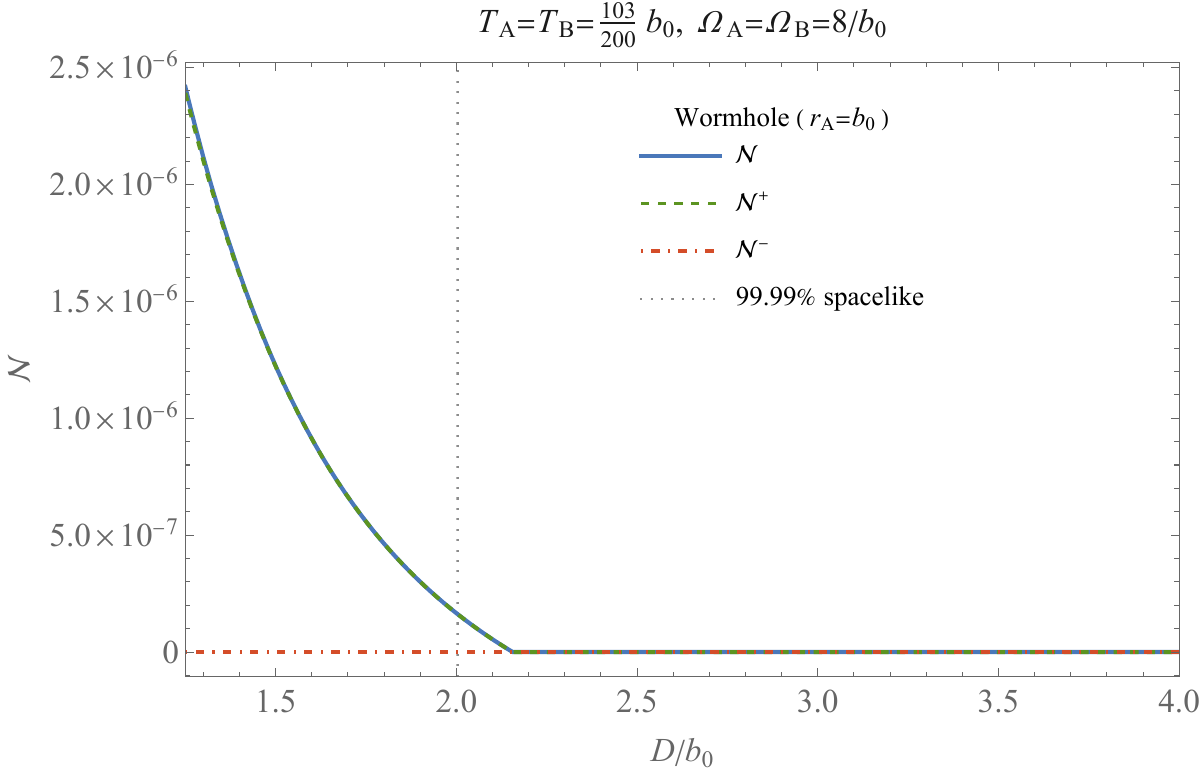}
		\label{figure17a}
	}
	\hfill
	\subfigure[]{
		\includegraphics[width=0.48\textwidth]{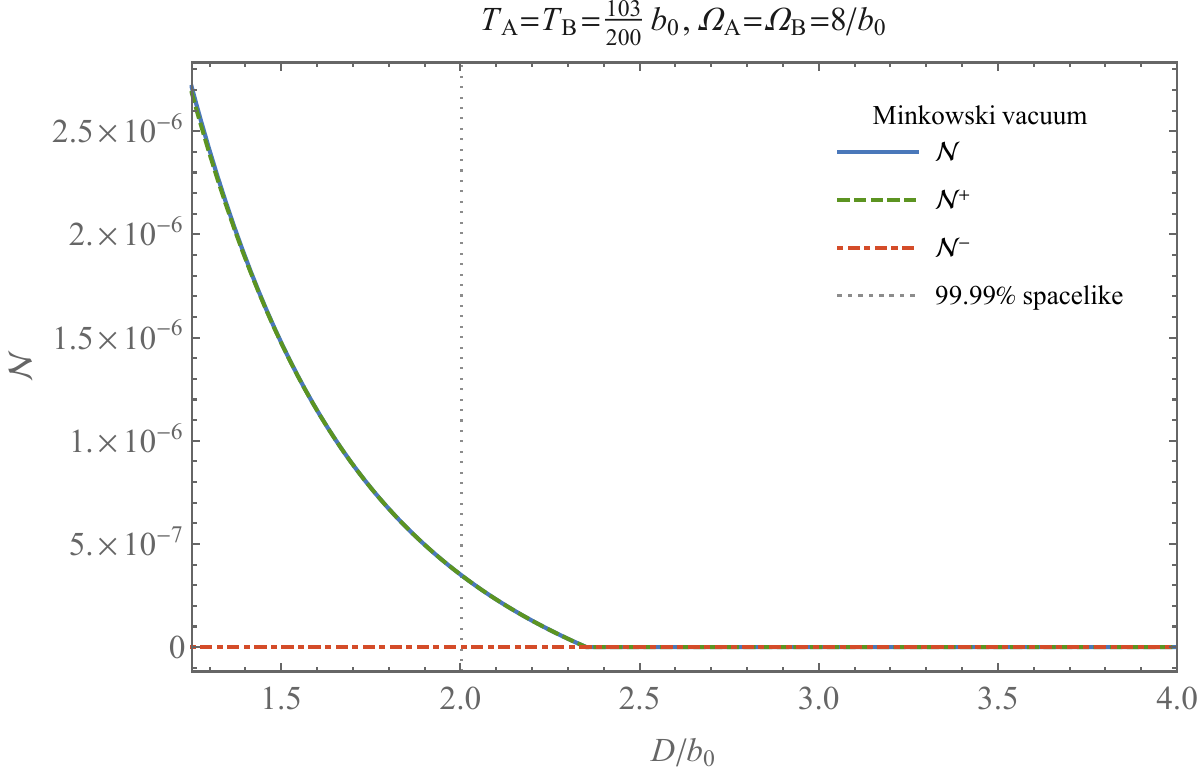}
		\label{figure17b}
	}
	\caption{The negativity $\mathcal{N}$, $\mathcal{N}^{+}$, and $\mathcal{N}^{-}$ as functions of $D/b_0$ in (a) the wormhole spacetime with detector $A$ fixed at the throat and (b) the Minkowski vacuum. The detector parameters are $T_A=T_B=\frac{103}{200}b_0$ and $\Omega_A=\Omega_B=8/b_0$. In both panels, the vertical dotted line marks the proper separation at which $99.99\%$ of the total Gaussian switching weight lies in the spacelike-separated region.}
	\label{figure17}
\end{figure*}

To further clarify the origin of the entanglement acquired by the detectors, we examine $\mathcal{N}^{+}$ and $\mathcal{N}^{-}$ in Fig.\ref{figure17}. As shown in Figs.\ref{figure17a} and
\ref{figure17b}, $\mathcal{N}^{-}$ vanishes throughout the range of proper separations displayed in both panels. Meanwhile, the curves of $\mathcal{N}$ and $\mathcal{N}^{+}$ are nearly indistinguishable. These results indicate that field-mediated communication has a negligible
influence on the resulting negativity over this range of separations, and that the acquired entanglement is predominantly harvested from the preexisting vacuum entanglement of the field. Furthermore, the maximum separation for which $\mathcal{N}^{+}$ remains nonzero is smaller in the wormhole spacetime than in Minkowski spacetime. This indicates that the wormhole geometry also suppresses vacuum entanglement harvesting in the present configuration.

We next consider the second set of detector parameters  in (\ref{throat parameter}), which coincides with the first set of detector parameters considered in (\ref{symmetric parameter}).

\begin{figure*}[htbp]
	\centering
	\subfigure[]{
		\includegraphics[width=0.48\textwidth]{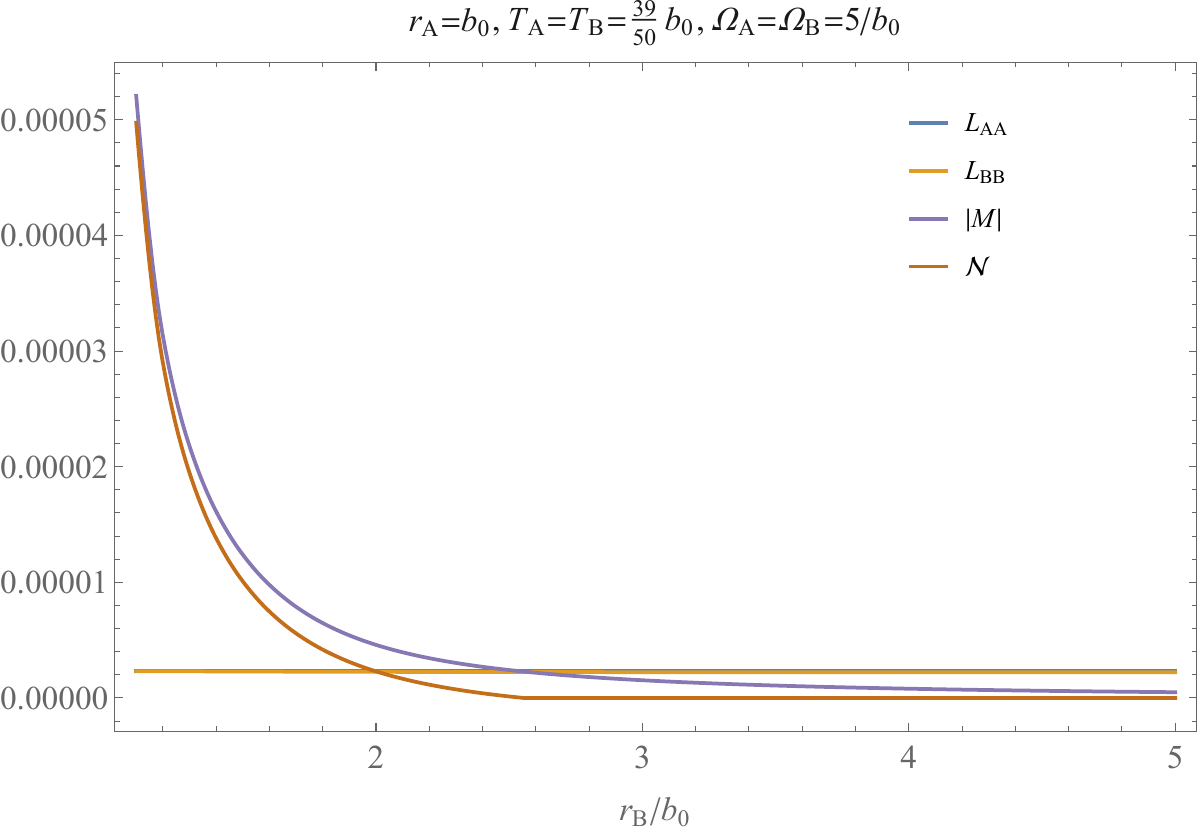}
		\label{figure18a}
	}
	\hfill
	\subfigure[]{
		\includegraphics[width=0.48\textwidth]{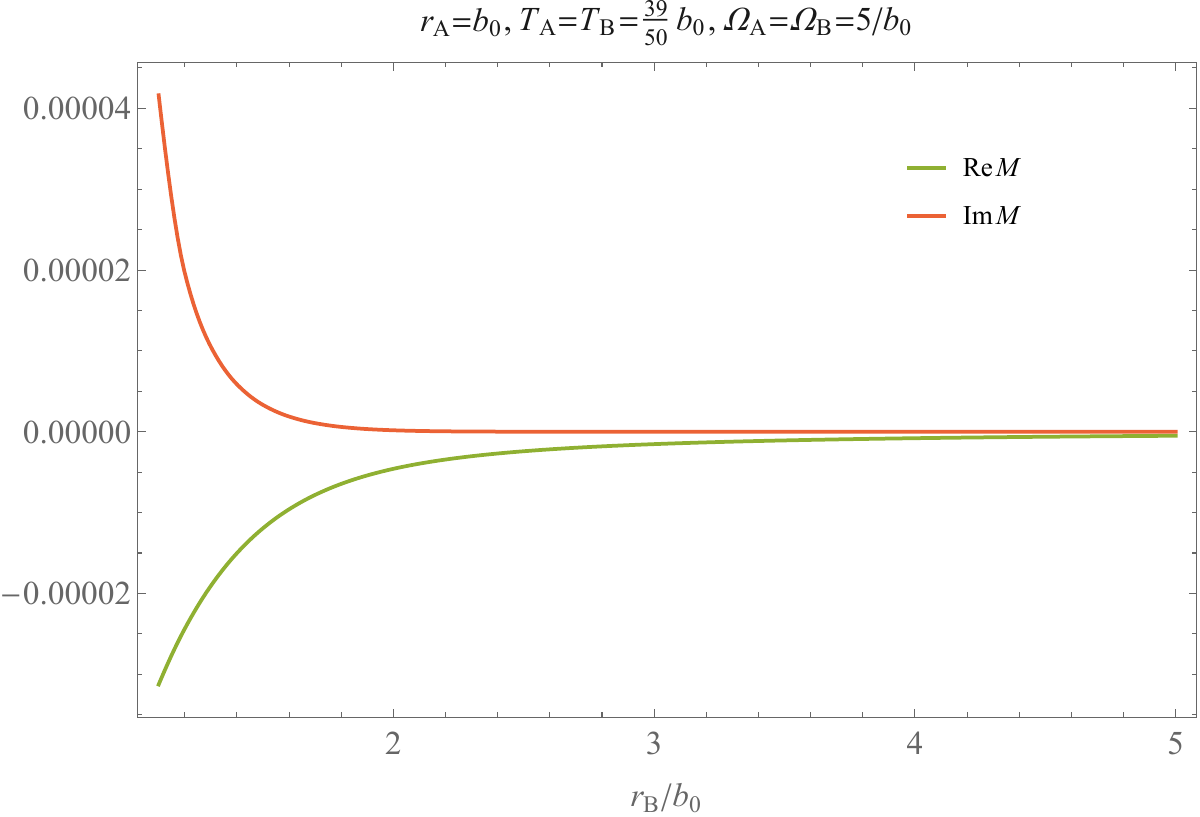}
		\label{figure18b}
	}
	\caption{(a) The local terms $L_{AA}$ and $L_{BB}$, the magnitude of the nonlocal term $|M|$, and the negativity $\mathcal{N}$ as functions of $r_B/b_0$. (b) The real and imaginary parts of $M$ as functions of $r_B/b_0$. Detector $A$ is fixed at the wormhole throat, $r_A=b_0$, and the detector parameters are $T_A=T_B=\frac{39}{50}b_0$ and $\Omega_A=\Omega_B=5/b_0$.}
	\label{figure18}
\end{figure*}

As shown in Fig.\ref{figure18a}, the radial dependence of the local and nonlocal terms is qualitatively similar to that observed in Fig.\ref{figure15a}. The two local terms remain nearly
indistinguishable, whereas $|M|$ and $\mathcal{N}$ decrease rapidly as the radial distance of detector $B$ from the throat increases. An interesting difference can be observed in Fig.\ref{figure18b}. When detector $B$ is sufficiently close to the throat, $|\text{Im}M|$ exceeds $|\text{Re}M|$, suggesting a more pronounced influence of field-mediated communication in this regime. However, $|\text{Im}M|$ decreases more rapidly with increasing $r_B$, and the real part of $M$ eventually becomes dominant.

\begin{figure}[htbp]
	\centering
	\includegraphics[width=0.4\linewidth]{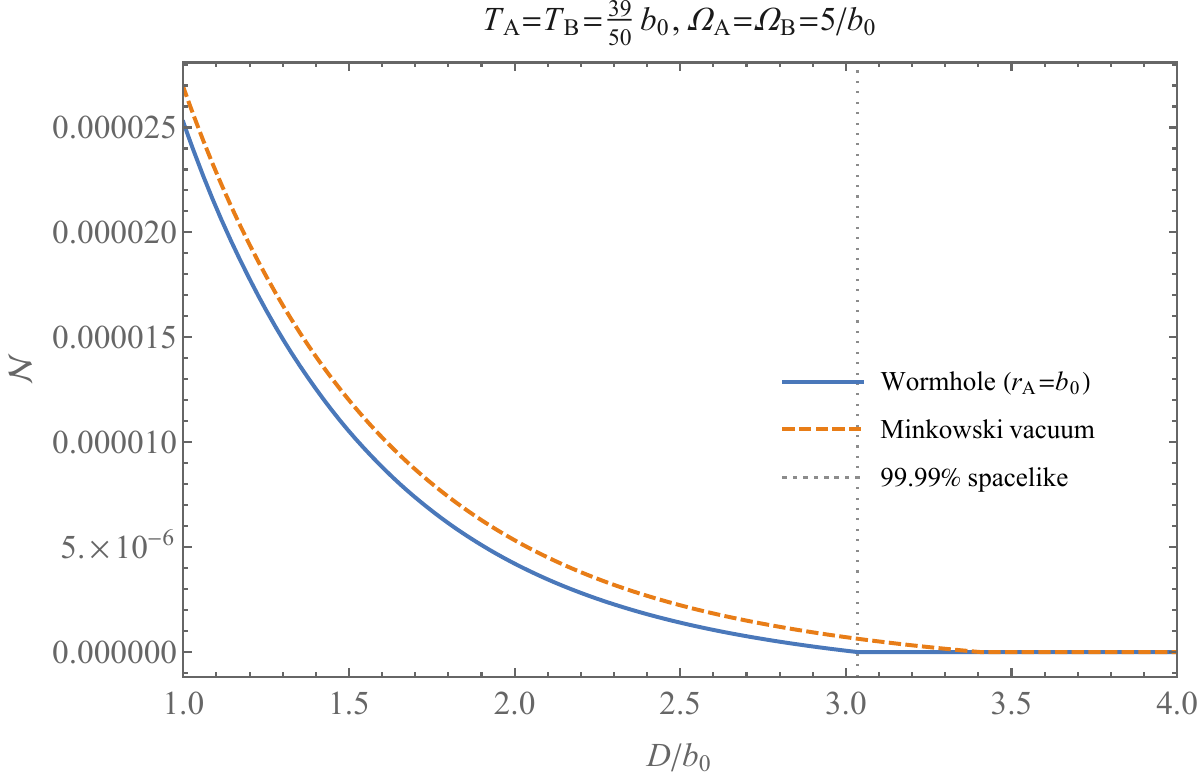}
	\caption{Comparison of the negativity $\mathcal{N}$ as a function of the dimensionless proper separation $D/b_0$ between the wormhole spacetime with detector $A$ fixed at the throat and the Minkowski vacuum. The detector parameters are $T_A=T_B=\frac{39}{50}b_0$ and $\Omega_A=\Omega_B=5/b_0$. The vertical dotted line marks the proper separation at which $99.99\%$ of the total Gaussian switching weight lies in the spacelike-separated region.}
	\label{figure19}
\end{figure}

Fig.\ref{figure19} presents a comparison of the negativity in the wormhole spacetime and the Minkowski vacuum. As in the previous case, the negativity decreases monotonically with increasing proper separation in both spacetimes. The negativity in the wormhole spacetime remains smaller than that in Minkowski spacetime whenever the latter is nonzero. Furthermore, the maximum separation over which the detectors can become entangled is again reduced by the wormhole geometry. Compared with Fig.\ref{figure16}, the negativity remains nonzero over a larger range of proper separations in both spacetimes.

\begin{figure*}[htbp]
	\centering
	\subfigure[]{
		\includegraphics[width=0.48\textwidth]{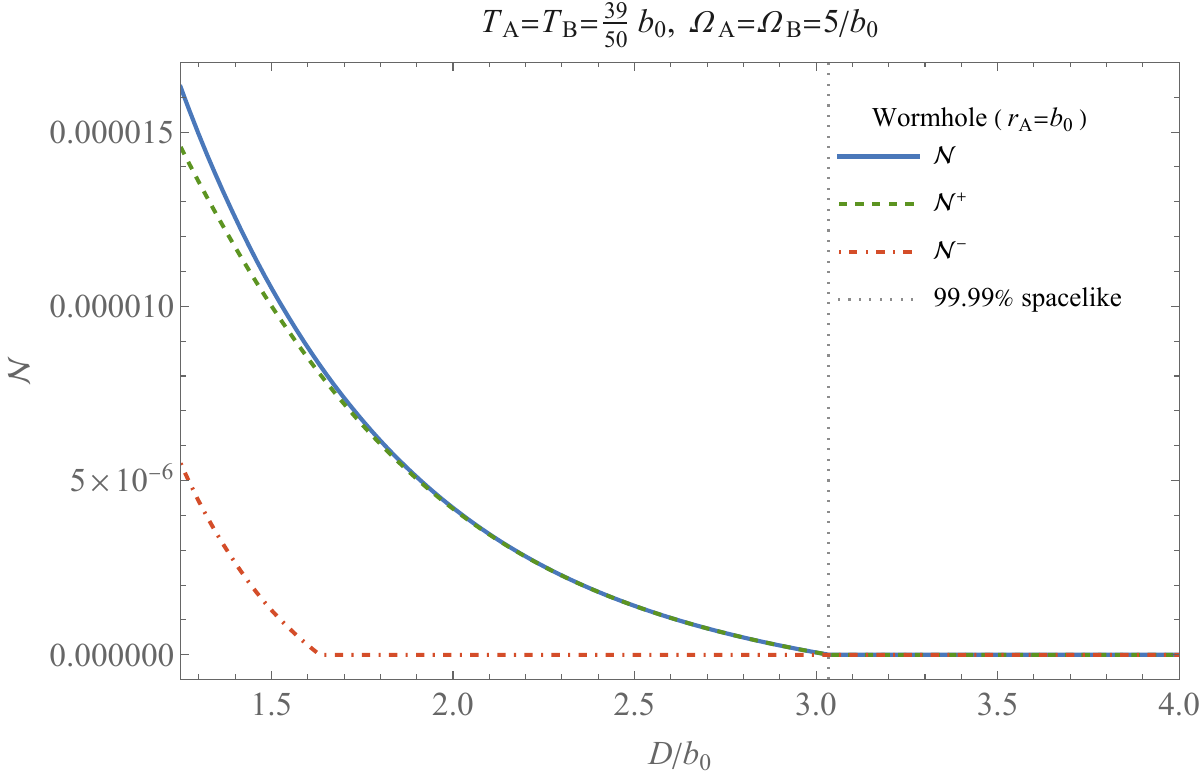}
		\label{figure20a}
	}
	\hfill
	\subfigure[]{
		\includegraphics[width=0.48\textwidth]{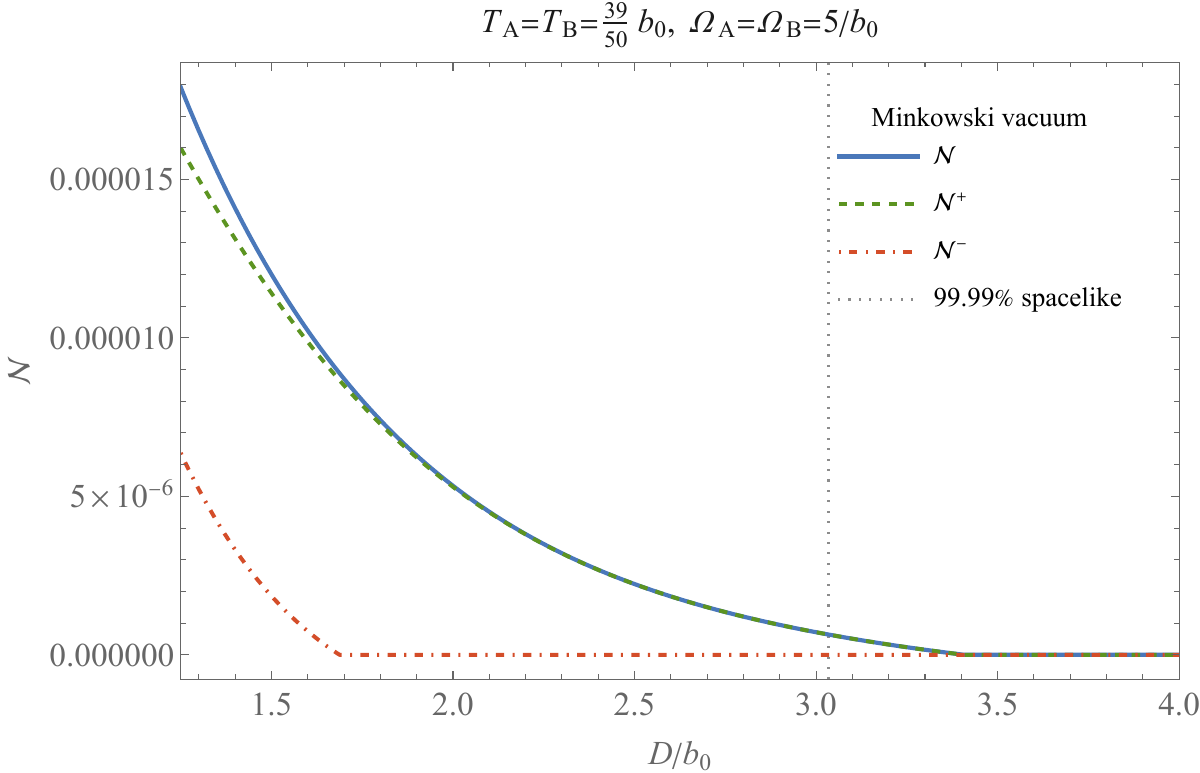}
		\label{figure20b}
	}
	\caption{The negativity $\mathcal{N}$, $\mathcal{N}^{+}$, and $\mathcal{N}^{-}$ as functions of $D/b_0$ in (a) the wormhole spacetime with detector $A$ fixed at the throat and (b) the Minkowski vacuum. The detector parameters are $T_A=T_B=\frac{39}{50}b_0$ and $\Omega_A=\Omega_B=5/b_0$. In both panels, the vertical dotted line marks the proper separation at which $99.99\%$ of the total Gaussian switching weight lies in the spacelike-separated region.}
	\label{figure20}
\end{figure*}

To examine the influence of field-mediated communication on the generation of detector
entanglement, we further investigate $\mathcal{N}^{+}$ and $\mathcal{N}^{-}$ in Fig.\ref{figure20}. In contrast to Fig.\ref{figure17}, $\mathcal{N}^{-}$ is now nonzero at small
separations in both spacetimes, indicating that field-mediated communication can contribute to the entanglement acquired by the detectors.

Note that the near-throat region in Fig.\ref{figure18b} where $|\text{Im}M|$ exceeds $|\text{Re}M|$
corresponds to proper separations smaller than those displayed in Fig.\ref{figure20a}. In both panels of Fig.\ref{figure20}, $\mathcal N^+$ is considerably larger than $\mathcal N^-$ whenever
both quantities are positive. As the separation increases, $\mathcal{N}^{-}$ rapidly decreases to zero, while the curves of $\mathcal{N}^{+}$ and $\mathcal{N}$ become nearly indistinguishable. This behavior suggests that the influence of field-mediated communication on the resulting negativity becomes negligible at sufficiently large separations, where the acquired entanglement is predominantly harvested from the preexisting vacuum entanglement of the quantum field. 

Furthermore, the maximum separation for which $\mathcal{N}^{+}$ remains nonzero is again smaller in the wormhole spacetime than in Minkowski spacetime, providing further evidence for the suppression of vacuum entanglement harvesting by the wormhole geometry.

\begin{figure*}[htbp]
	\centering
	\subfigure[]{
		\includegraphics[width=0.48\textwidth]{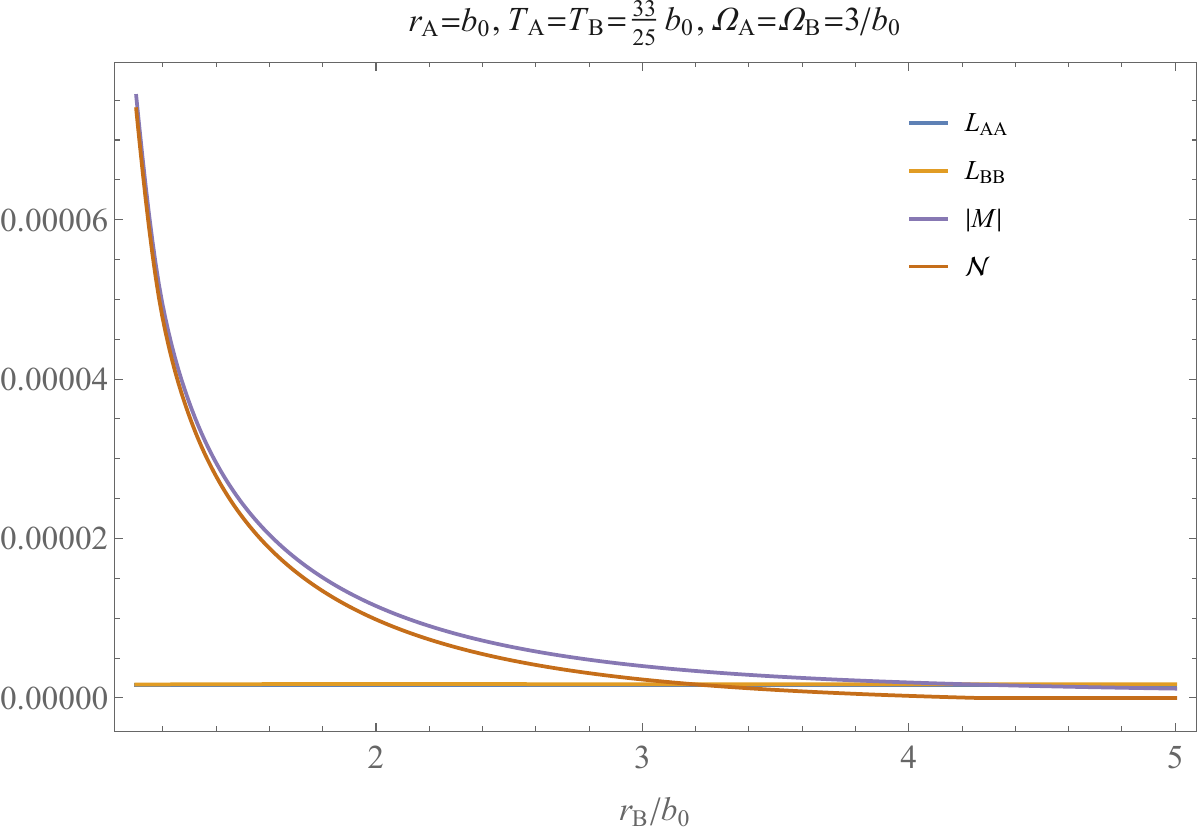}
		\label{figure21a}
	}
	\hfill
	\subfigure[]{
		\includegraphics[width=0.48\textwidth]{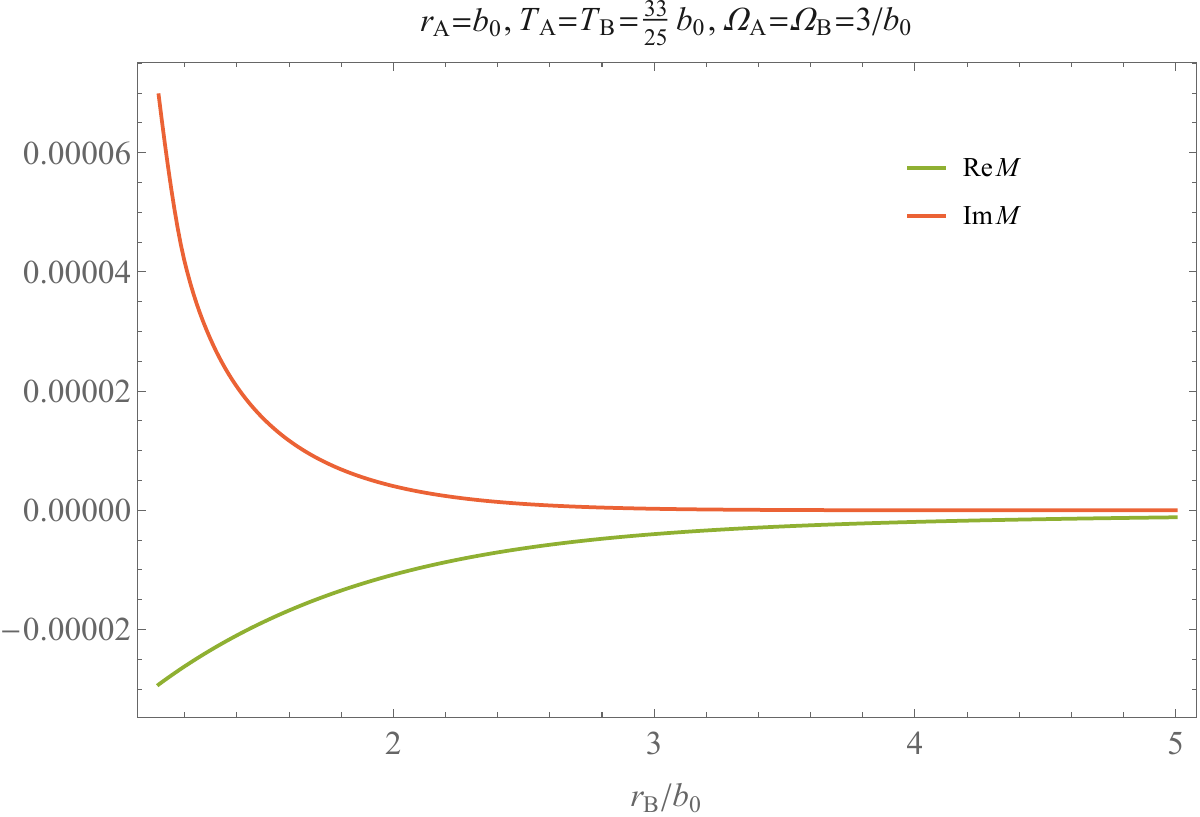}
		\label{figure21b}
	}
	\caption{(a) The local terms $L_{AA}$ and $L_{BB}$, the magnitude of the nonlocal term $|M|$, and the negativity $\mathcal{N}$ as functions of $r_B/b_0$. (b) The real and imaginary parts of $M$ as functions of $r_B/b_0$. Detector $A$ is fixed at the wormhole throat, $r_A=b_0$, and the detector parameters are $T_A=T_B=\frac{33}{25}b_0$ and $\Omega_A=\Omega_B=3/b_0$.}
	\label{figure21}
\end{figure*}

Finally, we consider the third set of detector parameters in (\ref{throat parameter}). As shown in Fig.\ref{figure21a}, the local terms $L_{AA}$ and $L_{BB}$ remain nearly indistinguishable throughout the radial range considered. Meanwhile, both $|M|$ and $\mathcal{N}$ decrease monotonically with increasing $r_B$. Compared with the previous two cases, the negativity remains nonzero over a considerably larger radial range. A more pronounced difference can be observed in Fig.\ref{figure21b}. When detector $B$ is located close to the throat, the magnitude of
the imaginary part of $M$ is considerably larger than that of its real part, suggesting an
increasingly important role of field-mediated communication. As $r_B$ increases,
$|\text{Im}M|$ decreases rapidly and eventually becomes much smaller than $|\text{Re}M|$. This behavior indicates a transition in the dominant contribution to the nonlocal term.

\begin{figure}[htbp]
	\centering
	\includegraphics[width=0.4\linewidth]{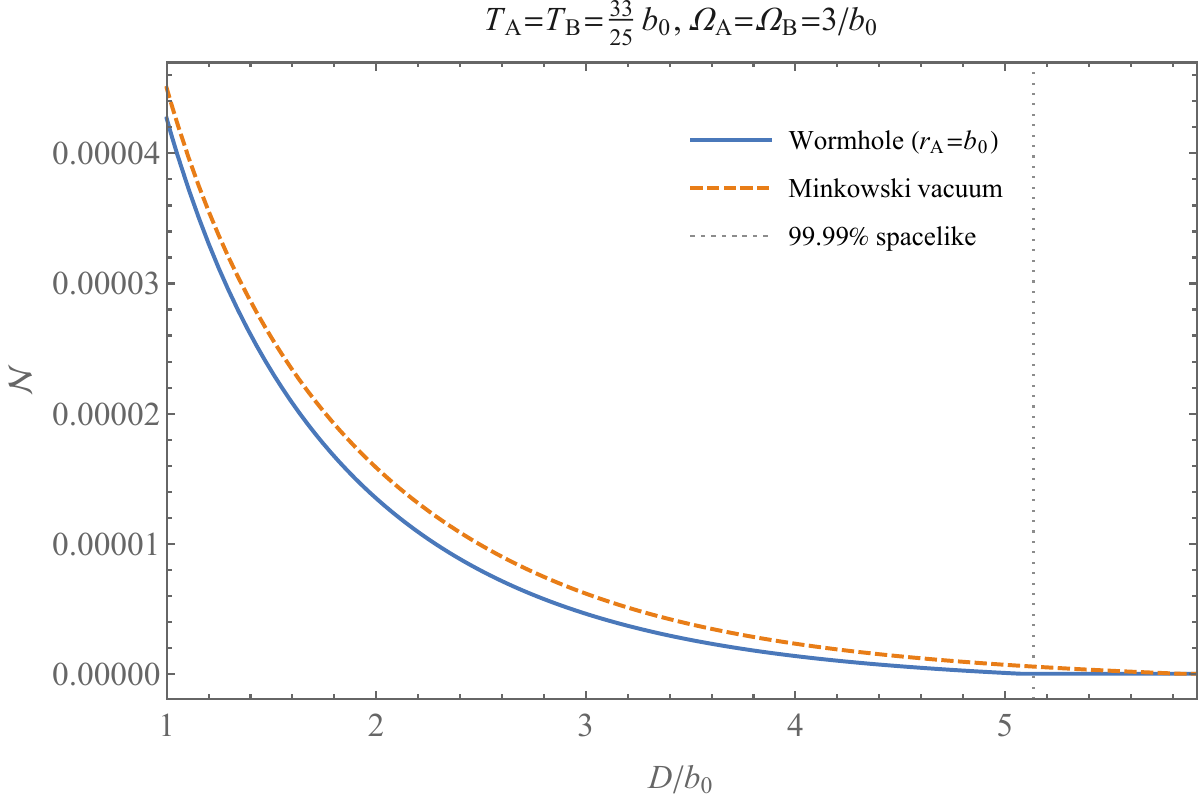}
	\caption{Comparison of the negativity $\mathcal{N}$ as a function of the dimensionless proper separation $D/b_0$ between the wormhole spacetime with detector $A$ fixed at the throat and the Minkowski vacuum. The detector parameters are $T_A=T_B=\frac{33}{25}b_0$ and $\Omega_A=\Omega_B=3/b_0$. The vertical dotted line marks the proper separation at which $99.99\%$ of the total Gaussian switching weight lies in the spacelike-separated region.}
	\label{figure22}
\end{figure}

In Fig.~\ref{figure22}, we compare the negativity in the wormhole spacetime with that in the
Minkowski vacuum for the same detector parameters. The qualitative behavior observed in the previous two cases persists. The negativity decreases monotonically with increasing proper separation in both spacetimes, and the wormhole geometry suppresses both the amount of entanglement acquired by the detectors and the maximum separation over which they can become entangled.

\begin{figure*}[htbp]
	\centering
	\subfigure[]{
		\includegraphics[width=0.48\textwidth]{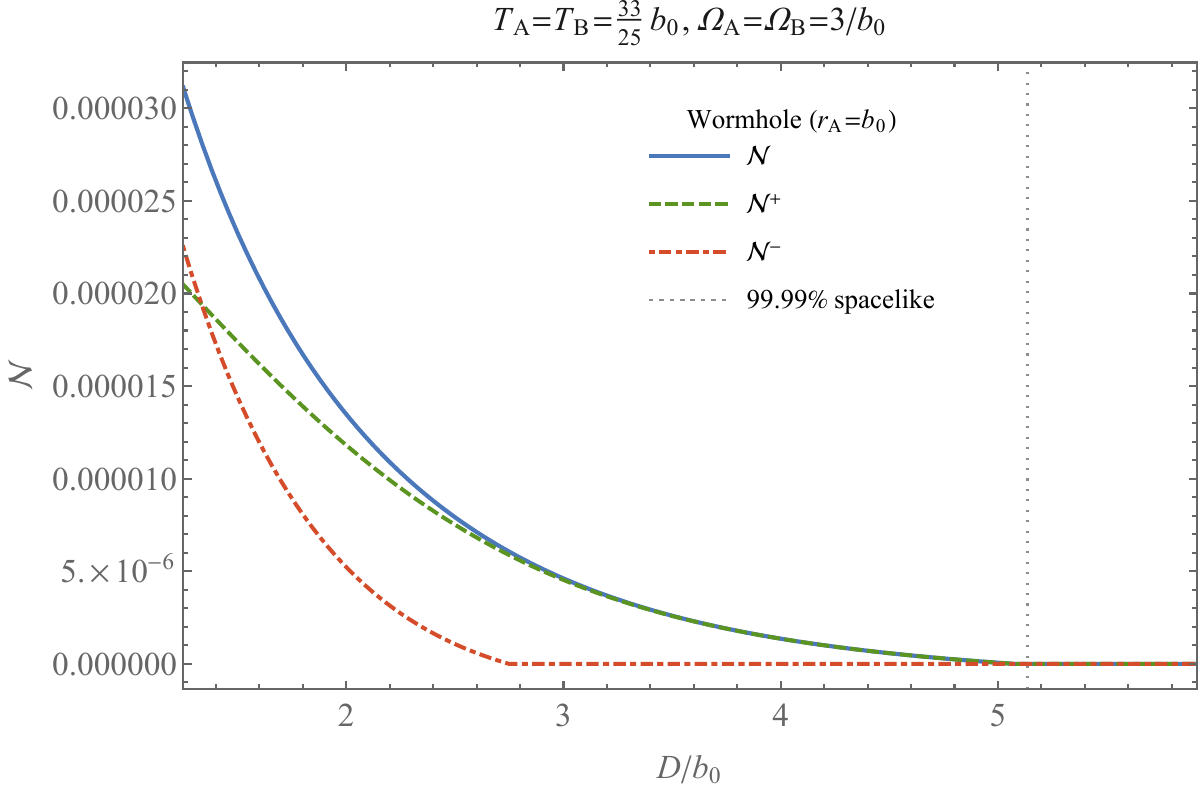}
		\label{figure23a}
	}
	\hfill
	\subfigure[]{
		\includegraphics[width=0.48\textwidth]{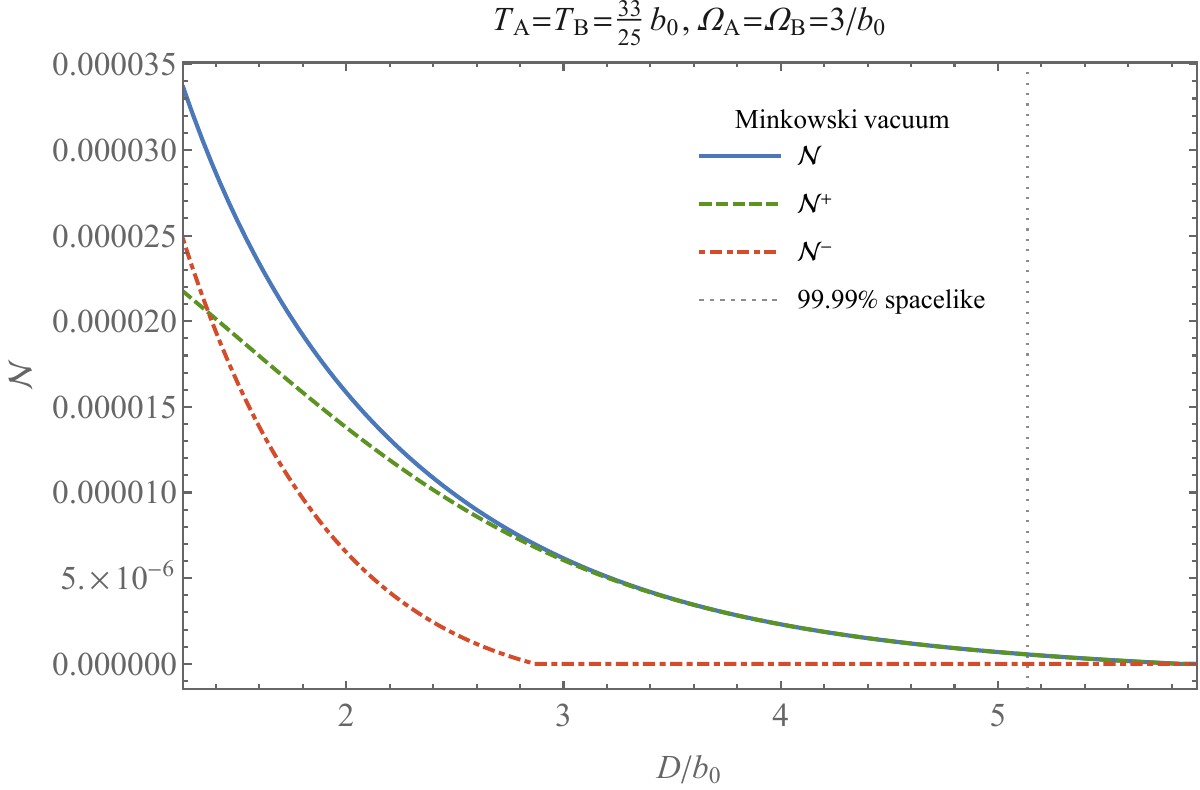}
		\label{figure23b}
	}
	\caption{The negativity $\mathcal{N}$, $\mathcal{N}^{+}$, and $\mathcal{N}^{-}$ as functions of $D/b_0$ in (a) the wormhole spacetime with detector $A$ fixed at the throat and (b) the Minkowski vacuum. The detector parameters are $T_A=T_B=\frac{33}{25}b_0$ and $\Omega_A=\Omega_B=3/b_0$. In both panels, the vertical dotted line marks the proper separation at which $99.99\%$ of the total Gaussian switching weight lies in the spacelike-separated region.}
	\label{figure23}
\end{figure*}

As shown in Fig.\ref{figure23}, $\mathcal N^-$ initially exceeds $\mathcal N^+$ in both spacetimes but decreases more rapidly with increasing separation. The two curves cross at a positive value, where $|\text{Re}M|=|\text{Im}M|$. At larger separations, $\mathcal N^-$ vanishes, while $\mathcal N^+$ becomes nearly indistinguishable from $\mathcal N$, suggesting that the acquired entanglement is predominantly harvested from the preexisting vacuum entanglement.

For all three sets of detector parameters considered in the throat configuration, the wormhole geometry suppresses both the amount of entanglement acquired by the detectors and the maximum proper separation over which they can become entangled, compared with the Minkowski vacuum. At larger separations for which the negativity remains positive, $\mathcal N^-$ vanishes and $\mathcal N^+$ becomes nearly indistinguishable from $\mathcal N$, indicating that field-mediated communication has little influence on the resulting negativity in this regime.

Finally, we compare the two spatial configurations for the two sets of detector parameters common to both, namely $(T/b_0,\Omega b_0)=(39/50,5)$ and $(33/25,3)$. Comparing Fig.\ref{figure7} and Fig.\ref{figure19}, as well as Fig.\ref{figure10} and Fig.\ref{figure22}, we find that placing one detector at the throat extends the range of detector entanglement relative to the symmetric configuration, although this range remains shorter than in the Minkowski vacuum. The same ordering is observed for the range of positive $\mathcal N^+$, as shown in Fig.\ref{figure8} and Fig.\ref{figure20} and Fig.\ref{figure11} and Fig.\ref{figure23}. These results indicate that entanglement harvesting in the wormhole spacetime depends on both the proper separation between the detectors and their individual positions relative to the throat.

\section{Conclusions}

In this paper, we have studied vacuum entanglement harvesting in a four-dimensional zero-tidal-force traversable wormhole. We considered two identical static Unruh--DeWitt detectors
coupled to a massless minimally coupled quantum scalar field in the static vacuum. We compared symmetric placement across the throat with a configuration in which one detector is at the throat and the other is in an exterior region.

At fixed $l$, a Gaussian factor suppresses $\text{Re}I_{M,l}$ at high frequencies, whereas
$\text{Im}I_{M,l}$ has an oscillatory $O(\omega^{-2})$ tail. Although the frequency integral converges, this tail produces residual oscillations at finite cutoffs. To suppress these oscillations, we adapted the self-cancellation method of Levi and Ori \cite{Levi:2015eea,Levi:2016paz}, previously used to compute the renormalized stress-energy tensor. To our knowledge, this is the first application of self-cancellation to accelerate the convergence of the frequency integrals for $\text{Im}M_l$ in entanglement harvesting.

For both configurations and all detector parameters studied, the leading-order negativity $\mathcal N$ is smaller in the wormhole spacetime than in the Minkowski vacuum at the same proper separation. The wormhole also reduces the maximum proper separation at which the detectors become entangled.

With identical detectors and synchronized Gaussian switching centered at $t=0$, the field anticommutator and commutator determine $\text{Re}M$ and $\text{Im}M$, respectively. We computed $\mathcal N^+$ and $\mathcal N^-$ by retaining each contribution to $M$ separately while keeping
the local responses unchanged. The commutator can contribute appreciably at short separations. At larger separations, we find a regime in which $\mathcal N^-$ is zero while $\mathcal N^+$ remains positive and closely follows $\mathcal N$. In both configurations, the range of positive $\mathcal N^+$ is shorter in the wormhole spacetime than in the Minkowski vacuum.

The location of the detectors relative to the throat also affects the entanglement range. For each of the two parameter sets common to both configurations, we find an interval of proper separations over which $\mathcal N$ is positive when one detector is at the throat but vanishes for symmetric
placement across the throat. Placing one detector at the throat also extends the range of positive $\mathcal N^+$.

\section{Acknowledgments}
This work is supported by the National Natural Science Foundation of China with Grant No. 12275087.

\end{document}